\let\KernelLabel\label
\documentclass[aps,prx,superscriptaddress,onecolumn,11pt,tightenlines,amsmath,amssymb]{revtex4-2}
\let\label\KernelLabel

\usepackage[T1]{fontenc}
\usepackage{lmodern,amsthm,microtype}
\usepackage{booktabs,enumerate,graphicx,xcolor}
\usepackage[hidelinks,pdfusetitle,bookmarksnumbered,linktoc=all]{hyperref}
\usepackage{bookmark}
\InputIfFileExists{glyphtounicode-cmex.tex}{}{}

\usepackage{etoolbox}
\makeatletter
\patchcmd{\@bibdataout@aps}
  {author="08",editor="1",pages="0"}
  {author="48",editor="1",pages="1"}{}{}
\makeatother

\newtheorem{theorem}{Theorem}

\newtheorem{lemma}{Lemma}[section]
\newtheorem{corollary}{Corollary}

\newcommand{\rank}{\operatorname{rank}}
\newcommand{\ind}{\mathbf 1}
\newcommand{\F}{\mathbb F_2}
\newcommand{\E}{\mathbb E}
\newcommand{\supp}{\operatorname{supp}}
\newcommand{\im}{\operatorname{im}}
\newcommand{\dist}{\operatorname{dist}}
\newcommand{\poly}{\operatorname{poly}}
\newcommand{\ee}{\mathrm e}

\DeclareRobustCommand{\proofnote}[1]{}
\newcommand{\proofappendix}[2]{%
  \section{#1\texorpdfstring{\proofnote{#2}}{}}}
\makeatletter
\newcommand{\appendixcontents}{%
  \begingroup
  \renewcommand{\tocname}{Contents of the appendices}%
  \renewcommand{\proofnote}[1]{\enspace\textit{(##1)}}%
  \let\savedcontentsline\contentsline
  \let\contentsline\@gobblefour
  \def\appendix@toc{\let\contentsline\savedcontentsline}%
  \tableofcontents
  \endgroup}
\makeatother

\begin{document}
\title{Minimum-weight decoding of general qLDPC codes with linear expected sequential time and logarithmic expected parallel time}

\author{Yuanchen Zhao}
\thanks{Y. Zhao and Y. Yuan are co-first authors.}
\affiliation{State Key Laboratory of Low Dimensional Quantum Physics, Department of Physics, Tsinghua University, Beijing 100084, China}
\affiliation{Frontier Science Center for Quantum Information, Beijing 100184, China}

\author{Yi Yuan}
\thanks{Y. Zhao and Y. Yuan are co-first authors.}
\affiliation{State Key Laboratory of Low Dimensional Quantum Physics, Department of Physics, Tsinghua University, Beijing 100084, China}
\affiliation{Frontier Science Center for Quantum Information, Beijing 100184, China}

\author{Dong E. Liu}
\email[Corresponding author: ]{dongeliu@mail.tsinghua.edu.cn}
\affiliation{State Key Laboratory of Low Dimensional Quantum Physics, Department of Physics, Tsinghua University, Beijing 100084, China}
\affiliation{Frontier Science Center for Quantum Information, Beijing 100184, China}
\affiliation{Beijing Academy of Quantum Information Sciences, Beijing 100193, China}
\affiliation{Hefei National Laboratory, Hefei 230088, China}

\begin{abstract}
Minimum-weight decoding (MWD) is highly effective at suppressing logical errors in general quantum low-density parity-check (qLDPC) codes but can take exponential time in the worst case.
Here, we introduce the Iterative Deepening Local Search (IDLS) decoder for MWD of general qLDPC codes. Under local stochastic noise below a constant threshold, its expected running time grows linearly with the code length in the sequential implementation and logarithmically in the parallel implementation.
For code families with at least logarithmic distance, the standard results for MWD then imply that the logical error probability decays exponentially with the code distance under sufficiently weak noise.
We also prove that both expected running times are asymptotically optimal among universal deterministic decoders for qLDPC codes.
We also show that the probability of exceeding a given decoding time budget decreases at least polynomially with the budget. Our work establishes MWD as a universal decoding strategy for qLDPC codes with rigorous guarantees on both error suppression and average computational efficiency.

\end{abstract}
\maketitle

\section{Introduction}\label{sec:intro}
Quantum error correction (QEC) is central to fault-tolerant quantum computation (FTQC), as it protects logical qubits by encoding them redundantly across multiple physical qubits and using syndrome measurements to detect and correct errors without disturbing the encoded information \cite{Shor1995,Steane1996}. Quantum low-density parity-check (qLDPC) codes \cite{BreuckmannEberhardt2021} are widely used in QEC because their sparse parity checks simplify experimental implementation, and certain code families achieve linear scaling of both the number of logical qubits and the code distance \cite{PanteleevKalachev2022,LeverrierZemor2022}, paving the way for low-overhead FTQC \cite{Gottesman,FawziGrospellierLeverrier2018,NguyenPattison2025,HanLiu2026}.

A key challenge in implementing qLDPC codes is designing a decoder that determines the appropriate correction from the measured syndrome~\cite{Roffe2020,Hillmann2025}. For large-scale FTQC, the classical cost of decoding should scale favorably with the code length, and rigorous guarantees on the logical error rate are highly desirable. A universal decoder that applies for general qLDPC codes would further decouple code design from decoder design, allowing new codes to be developed and evaluated without having to tailor a decoding algorithm to the specific structure for each code family~\cite{DecisionTree}. 
A natural goal is therefore to combine all these features into a single decoding algorithm. Can a universal decoder achieve both classical computational efficiency and rigorous guarantees on the logical error rate? 

In recent years, decoders based on belief propagation (BP) have been extensively studied and widely used for qLDPC codes~\cite{PoulinChung2008,PanteleevKalachev2021,Roffe2020,KuoLai2022,WolanskiBarber2024,Hillmann2025,deMartiiOlius2026,Muller2026}. These heuristic decoders are applicable to general qLDPC codes and can achieve polynomial worst-case running times. Despite their promising performance in numerical simulations~\cite{Bravyi2024,Xu2024,Zhao2026,Bhardwaj2026} and experiments~\cite{GoogleQuantumAI2023,Wang2026,Brown2026,Liu2026}, they lack rigorous guarantees on the logical error rate for general qLDPC codes. In particular, BP+OSD can fail to correct errors of weight substantially below half the code distance even for bivariate bicycle codes~\cite{Fregona2026}. 
Such guarantees have been established for many efficient single-shot decoders, although these decoders rely on the specific structure of particular qLDPC code families~\cite{Bombin2015,FawziGrospellierLeverrier2018,KubicaVasmer2022,Gu2024,NguyenPattison2025,GolowichChangZhu2025,HanLiu2026,ZhaoHanLiu2026}. More recently, building on the connection between linear confinement and single-shot error correction~\cite{Quintavalle2021}, Midha et al.~\cite{Midha2026} introduced a universal local inference decoder for CSS qLDPC codes with linear confinement that runs in linear expected time under sufficiently weak local stochastic noise.

Minimum-weight decoding (MWD) is a natural goal for decoder design, as it combines universality with rigorous error-correction guarantees. For any qLDPC code, MWD selects a correction that acts on the fewest qubits among all corrections consistent with the measured syndrome. This simple decoding rule guarantees the correction of all errors of weight less than half the code distance and plays a central role in establishing fault-tolerant threshold theorem for general qLDPC codes and analyzing the performance of fault-tolerant quantum memories \cite{Dennis2002,KovalevPryadko,Gottesman,DumerKovalevPryadko2015,Pattison2025,Han2026}. 

The main obstacle to implement MWD is its classical computational cost. Finding a minimum-weight correction for an arbitrary syndrome can take exponential time in the code length. Indeed, MWD has recently been shown to be NP-hard even for color codes with only $Z$ errors and surface codes with all three types of Pauli errors \cite{WaltersTurner,GuWangKubica,BazziKhater2026}. Efficient implementations of MWD are known in the special cases of with surface codes when $X$ and $Z$ errors are decoded separately, known as minimum-weight perfect matching (MWPM) \cite{Dennis2002,Fowler2015,HiggottGidney2025}.  For general qLDPC codes, several decoders, including MaxSAT-based decoders \cite{Berent2024,NoormandipourHaug2024}, the decision-tree decoder~\cite{DecisionTree}, the Tesseract decoder~\cite{Tesseract}, and fusion-based optimal decoding frameworks~\cite{ZhouFusionQ2026}, guarantee minimum-weight corrections, but none offers a rigorous guarantee of computational efficiency. The worst-case hardness of MWD, however, leaves open the possibility of efficient decoding on average under physical noise. Recently, Gibney et al.~\cite{Gibney2026} achieved exact MWD with high probability in near-linear time for 2D color codes under i.i.d. noise with $p=o(1/\log^2 n)$.

In this work, we introduce the Iterative Deepening Local Search (IDLS) decoder for minimum-weight decoding of general $[[n,k,d]]$ qLDPC codes. The decoder uses local searches to select a Pauli operator for each qubit. It progressively increases the search depth until local tests certify that the resulting correction has minimum weight for the measured syndrome. Under local stochastic noise below a constant threshold, the IDLS decoder runs in $O(n)$ expected time sequentially and $O(\log n)$ expected time in parallel. Our decoder is deterministic and returns a minimum-weight correction for every valid syndrome, with the expected running times taken over the physical noise distribution. Our decoder is fast on average because long searches are required only when errors are densely concentrated in large regions, which become exponentially rare at low error rates.
For code families with $d=\Omega(\log n)$, Gottesman's bound for MWD~\cite{Gottesman} then implies that the logical error probability decays exponentially with $d$ under sufficiently weak noise. We further prove that both expected running times are asymptotically optimal among universal deterministic decoders for qLDPC codes. Moreover, we show that the probability that decoding takes longer than $t$ decays at least as fast as an inverse power of $t$. In particular, error events that require exponential decoding time are exponentially rare in $n$.

The remainder of this paper is organized as follows. Section~\ref{sec:background} reviews qLDPC codes, minimum-weight decoding, and the local stochastic noise model. Section~\ref{sec:results} presents our main results on decoding time, runtime tail probabilities, and logical error rates. Section~\ref{sec:sketch} outlines our decoding algorithm and explains the key ideas behind its complexity analysis. We conclude in Section~\ref{sec:discussion} with a discussion of open problems and future directions. Appendix~\ref{sec:algorithm} provides a detailed description of the algorithm, and Appendices~\ref{sec:proof-main}--\ref{sec:proof-tail-lower} contain the proofs of Theorems~\ref{thm:main}--\ref{thm:tradeoff-lower}, respectively.

\section{Preliminaries}\label{sec:background}

An $n$-qubit Pauli operator $P(e)$ is specified by a binary symplectic vector $e\in\F^{2n}$ up to a global phase. The pair of bits $e_i\in\F^2$ specifies the Pauli operator on qubit $i$, with $(0,0),(1,0),(0,1),(1,1)$ corresponding to $I,X,Z,Y$, respectively. Pauli multiplication corresponds to binary addition. The support of $P(e)$ is $E=\supp(e)=\{i\in[n]:e_i\ne(0,0)\}$, and its weight is $|e|=|E|$. In particular, a $Y$ error contributes one to the weight.

Consider an $[[n,k,d]]$ stabilizer code encoding $k$ logical qubits into $n$ physical qubits. Its code space is the common $+1$ eigenspace of $m$ commuting Pauli operators called stabilizer checks. These checks generate the stabilizer group. The code distance $d$ is the minimum weight of a nontrivial logical Pauli operator. In a qLDPC code family, each check acts on at most $d_{\mathrm c}$ qubits and each qubit participates in at most $d_{\mathrm v}$ checks, where $d_{\mathrm c}$ and $d_{\mathrm v}$ are constants independent of $n$.

When a physical Pauli error $P(e)$ occurs in the code, measuring the stabilizer checks yields a binary syndrome $\sigma=He$, where $H:\F^{2n}\to\F^m$ is the syndrome map. We assume perfect syndrome measurements, so $\sigma_a=1$ if and only if $P(e)$ anticommutes with check $a$. Given a valid syndrome $\sigma\in\im H$, the decoder chooses a correction $P(c)$ with $Hc=\sigma$. Applying $P(c)$ returns the state to the code space. The correction succeeds if the residual operator $P(e+c)$ is a stabilizer up to a global phase. Otherwise, $P(e+c)$ acts nontrivially on the logical qubits, resulting in a logical error.

Many corrections can have the same syndrome. Minimum-weight decoding (MWD) selects one that acts on the fewest qubits,
\begin{equation}\label{eq:target}
 c_{\min}(\sigma)\in\operatorname*{arg\,min}_{c:\,Hc=\sigma}\,|c|.
\end{equation}
When several corrections have minimum weight, our decoder chooses one deterministically. MWD corrects every error of weight less than $d/2$. Indeed, $e$ itself satisfies $He=\sigma$, so $|c_{\min}(\sigma)|\le |e|$. If $|e|<d/2$, the residual operator has zero syndrome and weight at most $2|e|<d$, so it must be a stabilizer.

Realistic noise occurs randomly and is often modeled by a probabilistic distribution. 
Under the \emph{local stochastic noise model}~\cite{Gottesman,FawziGrospellierLeverrier} with strength $p\in[0,1]$, the probability that the random error support $E$ contains a given set of qubits $F$ satisfies
\begin{equation}\label{eq:noise}
 \Pr(F\subseteq E)\le p^{|F|},\qquad\forall F\subseteq[n].
\end{equation}
The types of Pauli errors on the qubits in $E$ may be chosen arbitrarily.
This model captures stochastic noise with locally decaying spatial correlation. For example, it describes independent errors by choosing $p$ as the largest single-qubit error rate.

\section{Main results}\label{sec:results}

We now present our main result.
Write $T_{\mathrm{seq}}$ and $T_{\mathrm{par}}$ for the running times
sequentially and in parallel, respectively. The actual runtime of the decoding algorithm depends on the input syndrome and thus depends on the error configuration. Here we consider the average runtime over the noise distribution. 

\begin{theorem}[Efficiency of the IDLS decoder]\label{thm:main}
\interlinepenalty=10000
For any family of qLDPC codes, the IDLS decoder is a
deterministic minimum-weight decoder. Let
$p_{\mathrm{time}} = 1/[8(\mathrm e\Delta)^7]>0$,
where $\Delta=(d_{\mathrm c}-1)d_{\mathrm v}$.
Under local stochastic noise of strength $p\le p_{\mathrm{time}}$, the decoder has expected
running time $\E T_{\mathrm{seq}}=O(n)$ and worst-case classical memory $O(n)$.
The same algorithm also has a parallel implementation with expected
running time $\E T_{\mathrm{par}} = O(\log n)$ and worst-case classical memory $n^{O(1)}$ under the same noise conditions.
\end{theorem}

Our algorithm applies to general qLDPC codes and requires only stabilizer checks and the measured syndrome, with no knowledge of specific code properties or the underlying noise distribution.
Moreover, the Theorem also applies to classical binary LDPC codes~\cite{Gallager1962}.
Here the threshold value for the classical efficiency $p_{\mathrm{time}}$ is a conservative lower bound. The actual threshold value in practice could be larger than this bound.
We outline our decoding algorithm in Section~\ref{sec:sketch} and give the full proof of the Theorem in Appendix~\ref{sec:proof-main}. Our algorithm provides a universal decoding scheme for qLDPC codes that is classically efficient on average and offers rigorous error-correction guarantees, despite that the worst-case error events could possibly induce superpolynomial running time, which is unavoidable for a universal MWD unless $\mathsf{P}=\mathsf{NP}$~\cite{KuoLu2020,GuWangKubica}.
We also show that our algorithm achieves the optimal expected runtime by establishing the following lower bounds.

\begin{theorem}[Decoding time lower bounds]\label{thm:lower}
Consider any deterministic decoder for a family of $[[n,k,d]]$ qLDPC codes with $d\ge 2$. For every valid syndrome, its running times satisfy
\begin{equation}\label{eq:lower-general}
 T_{\mathrm{seq}}=\Omega(n),\qquad
 T_{\mathrm{par}}=\Omega\left(\log\left(1+\frac{kd}{n}\right)\right).
\end{equation}
In particular, for any family of qLDPC codes with constant rate and distance $d=\Omega(n^\alpha)$ for some constant $\alpha>0$, under any noise distribution,
\begin{equation}\label{eq:lower}
 \E T_{\mathrm{seq}}=\Omega(n),\qquad \E T_{\mathrm{par}}=\Omega(\log n).
\end{equation}
\end{theorem}

Under sufficiently weak local stochastic noise, our decoder achieves the optimal scaling of both sequential and parallel expected running times among universal deterministic decoders for general qLDPC codes.
Indeed, the upper bounds in Theorem~\ref{thm:main} match the lower bounds in Theorem~\ref{thm:lower}. These lower bounds apply to any such decoder under any noise distribution and require neither minimum-weight decoding nor local stochastic noise. 
According to the theorem, the linear sequential running time is optimal for every nontrivial family of qLDPC codes. For parallel decoding, however, the dependence of the lower bound on both the code rate and the distance in Eq.~\eqref{eq:lower-general} leaves room for faster decoding at low code rates. A notable example is the surface code, for which $k=1$ and $d=\Theta(\sqrt n)$. Indeed, constant and even subconstant average parallel decoding times per syndrome extraction round have been reported for surface codes~\cite{Fowler2015,MikamiYamasaki2026}.

To analyze the logical error rate of our algorithm, since our decoder returns a minimum-weight correction for every valid syndrome, Gottesman's code capacity threshold theorem~\cite[Theorem~2]{Gottesman} applies directly.
\begin{corollary}[Code-capacity threshold]\label{cor:logical}
Consider an $[[n,k,d]]$ qLDPC stabilizer code and let $p_{\mathrm{th}}=(2\ee \Delta)^{-2}$. Under local stochastic Pauli noise of strength $p<p_{\mathrm{th}}$ and perfect syndrome measurements, the logical error rate of the IDLS decoder satisfies
\begin{equation}\label{eq:logical-decay}
 P_{\mathrm L}\le
 Cn
 \left(\frac{p}{p_{\mathrm{th}}}\right)^{d/2},
\end{equation}
where $C$ is a constant independent of $n$.
\end{corollary}
Here $p_{\rm th}$ is the threshold value of the logical error rate in distinguishing with the threshold $p_{\rm time}$ for the expected runtime, and we have $p_{\rm time} \leq p_{\rm th}$.
For code families with logarithmic distance $d=\rho \log n$, Eq.~\eqref{eq:logical-decay} gives $P_{\mathrm L}\le\ee^{-\Omega(d)}$ for each constant noise strength $p$ satisfying $p<p_{\mathrm{th}}\ee^{-2/\rho}$. For 
$d = \omega(\log n)$ it suffice to let $p< p_{\mathrm{th}}$.
If $p\le p_{\mathrm{time}}$ as well, our algorithm achieves the desired logical error suppression as well as the classical efficiency on average.

Although our decoder is efficient on average, decoding certain error configurations can still take exponential time. In FTQC, such long decoding times can delay subsequent quantum operations that depend on the decoding outcome. It is therefore important to quantify how often the decoding time exceeds a given time budget.

\begin{theorem}[Runtime tail upper bounds]\label{thm:tradeoff}
The IDLS decoder of Theorem~\ref{thm:main} satisfies
\begin{equation}\label{eq:tradeoff}
 \begin{aligned}
  \Pr(T_{\mathrm{seq}}>t)&\le \frac{Cn}{t^{1+c\log(1/p)}},
  &&\forall\, t\ge Cn,\\
  \Pr(T_{\mathrm{par}}>t)&\le \frac{C}{n\log(n+t)\,[n(n+t)]^{1+c\log(1/p)}},
  &&\forall\, t\ge C\log n.
 \end{aligned}
\end{equation}
Both bounds hold for any qLDPC code under local stochastic noise of strength
$0<p\le p_{\mathrm{time}}$.
The constants $C,c>0$ depend only on the degree bounds.
\end{theorem}
Theorem~\ref{thm:tradeoff} shows that our decoder runs in linear time with high probability. 
Moreover, as the physical error rate $p$ decreases, the exponent in the tail bound grows logarithmically, leading to a more rapid decay with $t$.
In particular, Theorem~\ref{thm:tradeoff} shows that exponentially long decoding runs are exponentially rare, with $\Pr(T_{\mathrm{seq/par}}>\ee^{\Theta(n)})\le\ee^{-\Omega(n)}$.
It also gives $\Pr(T_{\mathrm{seq/par}}>\poly(n))\le n^{-\Omega(1)}$
for any superlinear polynomial time budget.
An inverse-polynomial tail probability bound is also the best one can achieve for a universal deterministic minimum-weight decoder.
Under the assumption below, no deterministic minimum-weight
decoder can guarantee superpolynomial decay uniformly over all qLDPC
code families and local stochastic noise distributions.

\begin{theorem}[Runtime tail lower bounds]\label{thm:tradeoff-lower}
Assume that $\text{Clique}\notin\mathsf{FPT}_{\mathrm{uni}}$~\cite{ChenEickmeyerFlum2012}.
Let $a>0$ and consider any universal deterministic minimum-weight decoder for
qLDPC codes, allowing polynomial-time preprocessing of each code.

There exist a constant $b>0$ and a family of $[[n,k,d]]$ CSS qLDPC codes
with $k=\Theta(n)$ and $d=\Theta(n)$ such that, for every $0<p\le 1$,
each code in the family admits a local stochastic noise distribution
of strength $p$ under which
\begin{equation}\label{eq:tradeoff-lower}
 \Pr(T_{\mathrm{seq}}>n^a)\ge n^{-b\log(1/p)}.
\end{equation}
If the uniform parallel implementation uses a polynomial number of
processors, then under the same noise distribution,
\begin{equation}\label{eq:tradeoff-lower-par}
 \Pr(T_{\mathrm{par}}>n^a)\ge n^{-b\log(1/p)}.
\end{equation}
\end{theorem}

The complexity assumption in Theorem~\ref{thm:tradeoff-lower} rules out a
single deterministic algorithm that decides whether an $N$-vertex graph
contains a clique of size $r$ in time $f(r)N^c$, where $c$ is a constant
independent of $r$ and $f$ is an arbitrary, possibly noncomputable
function~\cite{ChenEickmeyerFlum2012}.
This assumption has also been used to establish computational lower bounds
for other problems~\cite{DoerrGnewuchWahlstrom2014,Zhang2026,Carminati2026}.

For any polynomial time budget $n^a$, Theorem~\ref{thm:tradeoff-lower} thus confirms that the tail probability cannot decay faster than an inverse polynomial with exponent proportional to $\log(1/p)$, matching the scaling of Theorem~\ref{thm:tradeoff} up to a constant factor in the exponent; Eqs.~\eqref{eq:tradeoff-lower} and~\eqref{eq:tradeoff-lower-par} share the same bound because polynomial parallelism yields at most a polynomial speedup (see Appendices~\ref{sec:proof-tail} and~\ref{sec:proof-tail-lower} for proofs). Having established these expected-time and tail guarantees, we next outline our decoding algorithm in Section~\ref{sec:sketch}.

\section{Algorithm overview}\label{sec:sketch}
\begin{figure}[htbp]
  \centering
  \begin{minipage}[c]{0.470\linewidth}
    \includegraphics[width=\linewidth]{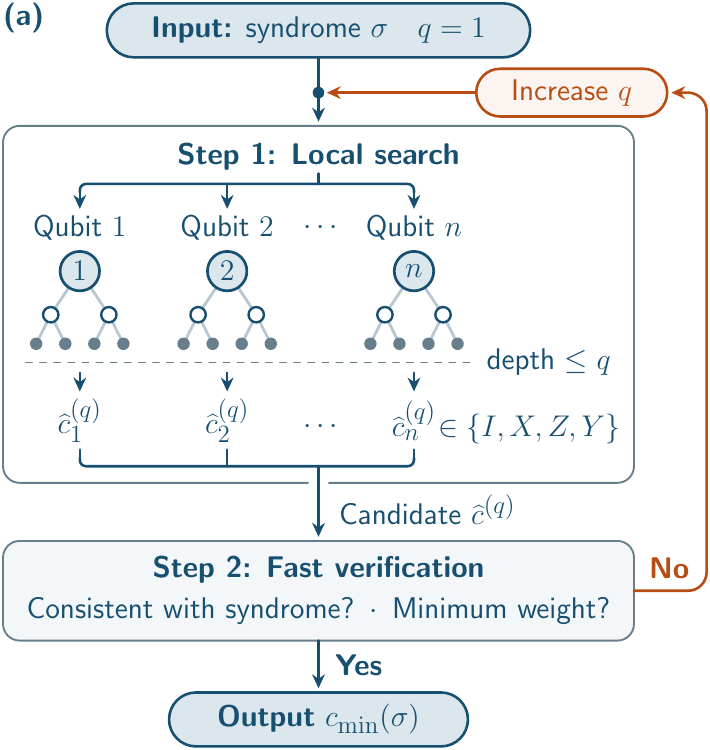}
  \end{minipage}\hfill
  \begin{minipage}[c]{0.510\linewidth}
    \includegraphics[width=\linewidth]{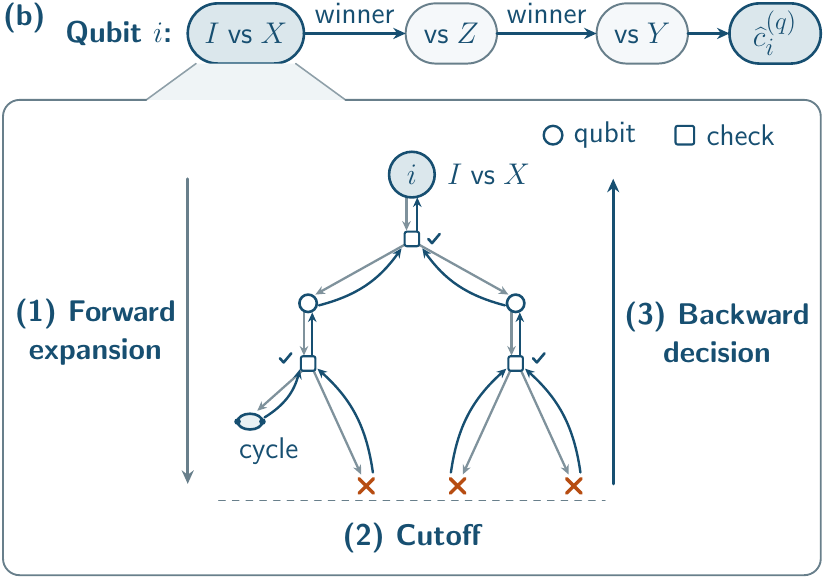}\par
    \nointerlineskip\vspace{0.027\textwidth}
    \includegraphics[width=\linewidth]{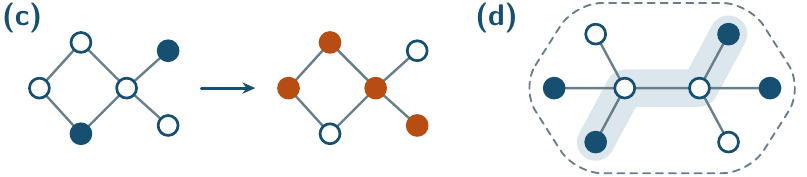}
  \end{minipage}
  \caption{\textbf{(a)}~Schematic of the IDLS decoder.
    \textbf{(b)}~Schematic of Step~1's single-qubit local search at scale $q$, comparing $\{I,X,Z,Y\}$ at qubit $i$ in pairs. Crosses ($\times$) mark branches cut off at weight $q/2$, and checkmarks ($\checkmark$) indicate checks matched to the measured syndrome $\sigma$.
    \textbf{(c),(d)}~Testing density on clusters is the key speedup of Step~2's fast verification (filled: nonidentity; hollow: $I$).
    \textbf{(c)}~Modifying every qubit of a non-dense cluster turns the hollow majority nonidentity (orange), strictly increasing the weight.
    \textbf{(d)}~Every dense cluster of size $\ge 2q$ (dashed) contains a dense subcluster in $[q,2q-1]$ (shaded), so checking $[q,2q-1]$ rules out all larger dense clusters.}
  \label{fig:algorithm-flow}
\end{figure}

The IDLS decoder searches for errors on the \emph{check-connectivity graph} $\mathcal G$~\cite{KovalevPryadko}, whose vertices are the $n$ physical qubits, with an edge between two qubits if they share a stabilizer check. It performs local searches of progressively increasing depth $q=1,2,\ldots,n+1$ (Fig.~\ref{fig:algorithm-flow}(a)). At depth $q$, it first runs a local search of depth at most $q$ from each qubit $i\in[n]$ solely to decide which Pauli label $\widehat c_i^{(q)}\in\{I,X,Z,Y\}$ to assign to qubit $i$ (Step~1, Section~\ref{sec:sketch-search}). It then assembles these single-qubit labels into a global candidate $\widehat c^{(q)}$ and applies a fast local test to verify its optimality (Step~2, Section~\ref{sec:sketch-cert}). If the test passes, the decoder accepts $\widehat c^{(q)}$ and halts; otherwise, it increases $q$ and repeats. As shown below, the procedure is guaranteed to halt by $q=n+1$, and the returned correction is provably the global minimum-weight solution $c_{\min}(\sigma)$.

We call a connected set of qubits in the check-connectivity graph $\mathcal G$ a \emph{cluster}.

\subsection{Step 1: Local search}\label{sec:sketch-search}
At scale $q$, the local search determines the candidate label $\widehat c_i^{(q)}$ at a single qubit $i$ without solving the entire code (Appendix~\ref{sec:candidate}). On the check-connectivity graph $\mathcal G$, the search compares the four Pauli labels $\{I,X,Z,Y\}$ at $i$ in pairs; each comparison explores a local search tree rooted at $i$ that tracks two competing solutions on the region where they differ (Fig.~\ref{fig:algorithm-flow}(b)):
\begin{enumerate}[(1)]
 \item \emph{Forward expansion:} whenever the two solutions give opposite parities on a check, the search extends the region to that check's remaining qubits and continues recursively.
 \item \emph{Cutoff:} a branch stops once both solutions agree on every check (forming a cycle, so the lighter or preferred one wins) or once either reaches weight $q/2$ (the overweight one loses and the other wins). Since the two solutions differ at every qubit in the region, at least one reaches weight $q/2$ by size $q$.
 \item \emph{Backward decision:} working back from the cutoffs to $i$, each differing check keeps only the solution whose surviving choices match its measured syndrome (at most one can), returning the winner at $i$.
\end{enumerate}
Once the pairwise comparisons finish, all temporary labels outside $i$ are discarded, leaving only $\widehat c_i^{(q)}$. Expanding one check at a time is also used in search-based decoders~\cite{DecisionTree,Tesseract}; here, however, the search compares two local candidates to decide a single qubit rather than building a full correction.

The search directly recovers the optimal label $\widehat c_i^{(q)}=c_{\min,i}$ whenever $c_{\min}(\sigma)$ acts on fewer than half the qubits in every cluster of size at least $q$ containing $i$ (Lemma~\ref{lem:root}); once this holds everywhere, $\widehat c^{(q)}=c_{\min}(\sigma)$.

Each single-qubit search depends only on the syndrome within distance $q$ of $i$ in $\mathcal G$ and not on any other qubit's label. All $n$ local searches are therefore completely independent and directly parallelizable. In sequential decoding, not every qubit needs a local search at each $q$, further saving time (Section~\ref{sec:sketch-time}).

\subsection{Step 2: Fast verification}\label{sec:sketch-cert}
Fast verification checks two properties of a candidate correction $c$: syndrome consistency and minimum weight. Checking syndrome consistency ($Hc=\sigma$) is a fast sparse matrix--vector multiplication, while verifying minimum weight requires ensuring that no stabilizer or logical operator lowers the weight of $c$ when added to it. We call such zero-syndrome Pauli strings \emph{cycles}; in fact, it suffices that no connected cycle in $\mathcal G$ lowers the weight of $c$~\cite{DumerKovalevPryadko2015,DumerKovalevPryadko2017} (Appendix~\ref{sec:exact}). However, enumerating all connected cycles is intractable. Instead, we check cycles of size $<q$ directly and rule out larger ones with a fast local density test (Appendix~\ref{sec:tests}).

Rather than identifying which large regions form cycles, the density test enforces a faster sufficient condition on all clusters. Call a cluster \emph{dense} for $c$ if at least half of its qubits are nonidentity. On any non-dense cluster, modifying every qubit necessarily increases the weight (Fig.~\ref{fig:algorithm-flow}(c)). Ruling out dense clusters of size $\ge q$ therefore eliminates all weight-lowering cycles of size $\ge q$. Crucially, this check remains local: every dense cluster of size $\ge 2q$ contains a dense subcluster of size in $[q,2q-1]$ (Fig.~\ref{fig:algorithm-flow}(d); Lemma~\ref{lem:cert}). Testing only sizes in $[q,2q-1]$ thus rules out all larger dense clusters.

Altogether, the scale-$q$ verifier checks three purely local conditions on $c$: syndrome consistency ($Hc=\sigma$), no weight-lowering connected cycle of size $<q$, and no dense cluster of size in $[q,2q-1]$. Passing all three therefore certifies that $c$ has global minimum weight (Lemma~\ref{lem:cert}). Although the density condition is stricter than checking large cycles alone, once $c_{\min}(\sigma)$ contains no dense cluster of size $\ge q$, Step~1 outputs $c_{\min}(\sigma)$ and verification passes (Lemma~\ref{lem:hit}). This condition holds automatically by $q=n+1$, guaranteeing termination with $c_{\min}(\sigma)$ on every valid syndrome.

\subsection{Complexity analysis}\label{sec:sketch-time}
Although local search and fast verification at scale $q$ take $\exp(O(q))$ time per qubit, a verification failure at scale $q$ requires a cluster of at most $3j$ qubits containing $j\ge q/2$ physical errors. The qubits in error need not themselves be connected. For $p\le p_{\mathrm{time}}$, the probability that a given qubit belongs to such a cluster decays exponentially in $q$~\cite{KovalevPryadko,Gottesman,FawziGrospellierLeverrier}, faster than the cost grows, keeping the expected time small (Appendix~\ref{sec:dense}).

In the sequential implementation, rather than recomputing all $n$ qubits at every scale $q$, the decoder updates selectively: when advancing from $q$ to $q+1$, it recomputes and retests only within a local neighborhood of failed tests, leaving passing regions untouched (Appendix~\ref{sec:seq-alg}). Consequently, the $\exp(O(q))$ work is paid only near such clusters, summing over $q$ to $O(1)$ expected time per qubit and yielding $\E T_{\mathrm{seq}}=O(n)$ overall with $O(n)$ worst-case memory (Appendix~\ref{sec:space}).

In the parallel implementation, the decoder instead runs local search and verification directly at scale $q=\Theta(\log n)$ across all $n$ qubits simultaneously, which takes $O(\log n)$ parallel steps and $n^{O(1)}$ memory. If verification fails at this scale, the decoder continues sequentially at larger scales; because such failures are rare, this continuation adds only $O(1)$ to the expected time, yielding $\E T_{\mathrm{par}}=O(\log n)$ overall (Appendices~\ref{sec:par-alg} and~\ref{sec:end}).

\section{Discussion and outlook}\label{sec:discussion}

We introduced the IDLS decoder, a deterministic algorithm that finds a minimum-weight
correction for every valid syndrome of any qLDPC stabilizer code.
Under sufficiently weak local stochastic noise, its expected running
time is linear in the block length sequentially and logarithmic
in parallel. Both expected running times are asymptotically optimal
among deterministic minimum-weight decoders over the class of qLDPC codes.

In FTQC, syndrome measurements are themselves subject to errors and are typically repeated over multiple rounds. In this setting, MWD seeks a minimum-weight history of data and measurement errors that accounts for the observed syndrome changes~\cite{Gottesman}. Our algorithm readily extends to this setting, as the resulting decoding problem in spacetime shares the same sparse structure as the original qLDPC code. An important question for real-time quantum error correction is how efficiently our decoder can process successive rounds of syndrome measurements under circuit-level noise.

Another interesting direction is to explore the classical efficiency of MWD beyond stochastic Pauli noise. Recently, Han et al.~\cite{Han2026} showed that MWD achieves exponential suppression of logical errors under sufficiently weak local coherent noise and, more generally, local channel noise for qLDPC code families with $d=\Omega(\log n)$. Our decoder immediately inherits these error-correction guarantees. Whether such protection can also be achieved with the optimal expected running times established in this work remains an open question.


\begin{acknowledgments}
This work was supported by the National Natural Science Foundation of China (Grant No. T2650185, 92365111), the Quantum Science and Technology–National Science and Technology Major Project (Grant No. 2021ZD0302400), and Shanghai Municipal Science and Technology (Grant No. 25LZ2600200).
\end{acknowledgments}

\section*{AI disclosure}
The authors developed the overall strategy. Generative AI tools provided substantial assistance in developing the proof details and preparing the manuscript. The authors independently verified all arguments and take full responsibility for the results and presentation.

\bibliography{ref}

\clearpage
\appendixcontents

\clearpage
\appendix
\section{The IDLS decoder}\label{sec:algorithm}
This appendix specifies the IDLS decoder in full. Appendix~\ref{sec:tests} establishes the notation, the global preference order, and the scale-$q$ local optimality tests $\mathcal T_q$. Appendix~\ref{sec:candidate} defines the scale-$q$ candidate correction $\widehat c^{(q)}$ via the local comparison subroutine $\mathsf{Compare}_q$ and summarizes the conceptual scale-by-scale decoder in Algorithm~1. Because recomputing all $n$ qubits at every scale would be too slow when a single distant region fails, Appendices~\ref{sec:seq-alg} and~\ref{sec:par-alg} convert this conceptual procedure into our incremental sequential decoder and our logarithmic-depth parallel decoder, respectively.

\subsection{Setup and local certificates}\label{sec:problem}\label{sec:tests}
We use the notation of Section~\ref{sec:background}. The $n\ge 2$ qubits are indexed by $V=[n]$, and the $m$ nonempty checks by $C=[m]$. A correction $P(c)$ is represented by a binary vector $c\in\F^{2n}$. The label $c_i\in\F^2$ on qubit $i$ takes the values $(0,0),(1,0),(0,1),(1,1)$ for $I,X,Z,Y$, respectively. For a classical binary code, each label lies in $\F$. We write $\supp(c)=\{i\in V:c_i\ne 0\}$, $|c|=|\supp(c)|$, and $|c|_U=|\supp(c)\cap U|$ for $U\subseteq V$.

Let $d_{\mathrm c},d_{\mathrm v}\ge 2$ (without loss of generality) be integer bounds on the check weight and the number of checks per qubit, respectively. Then $m\le d_{\mathrm v}n$. The check-connectivity graph $\mathcal G$ has vertex set $V$, with two distinct qubits adjacent if they share a check. Its maximum degree is at most $\Delta=(d_{\mathrm c}-1)d_{\mathrm v}$. All distances and connected sets refer to $\mathcal G$; as in Section~\ref{sec:sketch}, we refer to a connected set of qubits in $\mathcal G$ interchangeably as a \emph{cluster}. Throughout the appendices, $\log$ denotes the natural logarithm and $\log_2$ denotes the base-$2$ logarithm.

For each check $a\in C$ with support $S_a$, the syndrome bit is a sum
of nonzero linear functionals
\begin{equation}
 (Hc)_a=\sum_{i\in S_a} h_{ai}(c_i),\qquad
 h_{ai}\colon\F^2\longrightarrow\F.
\end{equation}
For stabilizer codes, $h_{ai}(c_i)$ is the symplectic inner product
of $c_i$ and the label of the check Pauli at qubit $i$. For classical
binary codes, $h_{ai}\colon\F\to\F$ is the identity.

Given a valid syndrome $\sigma=He$, a correction $c$ is feasible if $Hc=\sigma$. In contrast to degenerate maximum-likelihood decoding, which selects the most probable stabilizer coset~\cite{IyerPoulin}, minimum-weight decoding (MWD) selects a single minimum-weight representative,
\begin{equation}\label{eq:app-target}
 c_{\min}(\sigma)\in\operatorname*{arg\,min}_{c:\,Hc=\sigma}|c|.
\end{equation}
Because a syndrome may admit multiple minimum-weight corrections and our algorithm decides each qubit's label independently, we single out a unique target $c_{\min}(\sigma)$ by a deterministic preference order compatible with local comparisons. For assignments on the same domain, we prefer the one of smaller weight. At equal weight, we prefer
the earlier label in the list $I,X,Z,Y$ (or $0,1$) at the largest index
where the assignments differ. Extending both assignments identically
outside their common domain preserves this preference, so comparing two assignments locally on the region where they differ always agrees with their global comparison.

To certify that a candidate correction equals $c_{\min}(\sigma)$ without enumerating all large zero-syndrome cycles, we combine exact checks on small cycles with a local density condition that rules out weight-lowering cycles of size at least $q$. Call a connected set (cluster) $U$ \emph{dense} for a correction $c$ if at least
half its qubits carry nonzero labels ($2|c|_U\ge|U|$). At integer
scale $q\ge1$, let $\mathcal T_q$ consist of the following tests on $c$.
\begin{enumerate}[(i)]
 \item \textbf{Syndrome consistency.} Require $(Hc)_a=\sigma_a,\ \forall a$.
 \item \textbf{Density.} For every connected $U$ with
 $q\le |U|\le 2q-1$, require $2|c|_U<|U|$.
 \item \textbf{Local optimality.} For every nonempty connected $U$
 with $|U|<q$ and every zero-syndrome change $z$ with $\supp(z)=U$
 and $Hz=0$, require that $c$ be preferred to $c+z$.
\end{enumerate}
In test~(ii), the strict inequality $2|c|_U<|U|$ is needed because modifying all qubits of a half-occupied cluster can preserve the weight and yield a preferred correction; in test~(iii), restricting to connected supports suffices because disconnected zero-syndrome changes decompose across checks (Lemma~\ref{lem:cert}).
The support of a test is $S_a$ in~(i) and $U$ in~(ii) and~(iii).
A test is \emph{inside} a region $\Omega\subseteq V$ if its entire
support lies in $\Omega$; this localized notion lets us prove in Appendix~\ref{sec:exact} that regions separated from failed tests remain invariant when $q$ increases. For any correction $c$,
write $\mathcal T_q^{\mathrm{fail}}(c)$ for the set of
tests in $\mathcal T_q$ that fail on $c$.

\subsection{Local comparison subroutine \texorpdfstring{$\mathsf{Compare}_q$}{Compare}}\label{sec:candidate}
We next define the scale-$q$ candidate label $\widehat c_i^{(q)}$ at each qubit $i\in V$ using only syndrome information within distance $q$ of $i$. Our goal is that $\widehat c_i^{(q)}=c_{\min,i}$ whenever $c_{\min}$ has no dense cluster of size at least $q$ containing $i$. Set
$\nu_q=\lfloor(q-1)/2\rfloor$ and $h_q=2\nu_q+1\le q$.
Every non-dense cluster of size $q$ has weight strictly less than $q/2$, hence at most $\nu_q$. On a connected component of $\mathcal G$ having fewer than $q$ vertices, however, density test~(ii) is vacuous and $c_{\min}$ can exceed weight $\nu_q$, so we solve small components directly instead of applying a weight cap:
consider the connected component of $i$ in the check-connectivity graph.
If this component has fewer than $q$ vertices, enumerate its
assignments, keep those matching $\sigma$ on all incident checks, and
take the label at $i$ of the preferred minimum-weight assignment.
(All applicable tests in $\mathcal T_q$ still apply uniformly to such components, with test~(ii) vacuous.)

When the component of $i$ has at least $q$ vertices, we pit the single-qubit labels at $i$ against one another via a recursive subroutine $\mathsf{Compare}_q(U,c^{(1)},c^{(2)})$ that compares two partial assignments $c^{(1)},c^{(2)}$ on a cluster $U\ni i$ disagreeing at every qubit of $U$. The design rests on two invariants:
(1)~Because the two sides disagree everywhere on $U$, we have $|c^{(1)}|_U+|c^{(2)}|_U\ge|U|$, so by size $|U|=h_q=2\nu_q+1$ at least one side must exceed the cap $\nu_q$ and lose, guaranteeing termination at depth below $q$.
(2)~Whenever $c^{(1)}$ and $c^{(2)}$ induce opposite parities on a check $a$, any pair of extensions matching $\sigma_a$ must also produce opposite parities on at least one unassigned qubit $j\in S_a\setminus U$. We therefore recurse on all opposite-parity label pairs $(u,v)$ at $j$ (which automatically satisfy $u\ne v$, preserving everywhere-disagreement) and cross out every losing label. Afterward, whenever both sides have surviving labels at $j$, all surviving labels on both sides at $j$ share a single parity under $h_{aj}$ (otherwise one side has no surviving label at $j$), so at most one side can match $\sigma_a$.

To obtain $\widehat c_i^{(q)}$ on a component of size at least $q$, compare the singleton labels at $i$ in the order
$0,1$ or $I,X,Z,Y$, using the winner of each comparison as the
first side of the next (i.e., set $w\gets I$, then update $w\gets\mathsf{Compare}_q(\{i\},w,X)$, then against $Z$, and finally against $Y$; if neither side is compatible, the subroutine returns its first argument). Partial assignments are extended by zero
outside their domain, so $Hc^{(b)}$ denotes the syndrome of the zero-extended vector.

Formally, for a connected set $U\ni i$ and two partial assignments
$c^{(1)},c^{(2)}\in(\F^2)^U$ (in $\F^U$ for binary codes) differing at
every qubit of $U$, define
$\mathsf{Compare}_q(U,c^{(1)},c^{(2)})\in\{c^{(1)},c^{(2)}\}$ recursively as follows.
\begin{enumerate}
 \item \textbf{Weight cap and equal partial syndrome.} If a side exceeds
 weight $\nu_q$ on $U$, return the other side, taking the first if both
 exceed $\nu_q$. If neither exceeds $\nu_q$ and $Hc^{(1)}=Hc^{(2)}$, return the
 preferred side under the preference order of Appendix~\ref{sec:tests}.
 \item \textbf{Differing check.} Otherwise let $a$ be the smallest-index
 check on which $(Hc^{(1)})_a\ne(Hc^{(2)})_a$. Set
 $\theta_b=\sigma_a+(Hc^{(b)})_a\in\F$ for $b\in\{1,2\}$ (so $\theta_1\ne\theta_2$).
 If $S_a\setminus U=\varnothing$, return the unique side $c^{(b)}$ with $\theta_b=0$.
 \item \textbf{Recursive elimination.} For every $j\in S_a\setminus U$,
 initialize the sets of remaining labels $B_j^{(1)}=B_j^{(2)}=\F^2$
 (or $\F$ for binary codes). For each ordered pair of labels
 $(u,v)\in \F^2\times\F^2$ (or $\F\times\F$) with $h_{aj}(u)\ne h_{aj}(v)$ (which forces $u\ne v$),
 independently evaluate (without short-circuiting)
 \begin{equation}
  \mathsf{Compare}_q\bigl(U\cup\{j\},\ c^{(1)}\cup\{j\mapsto u\},\ c^{(2)}\cup\{j\mapsto v\}\bigr).
 \end{equation}
 Delete $u$ from $B_j^{(1)}$ if the first side loses, and delete
 $v$ from $B_j^{(2)}$ if the second side loses. Apply all deletions
 together.
 \item \textbf{Check compatibility.} Side $c^{(b)}$ ($b\in\{1,2\}$) is
 \emph{compatible} with check $a$ if there exist labels $u_j\in B_j^{(b)}$
 ($j\in S_a\setminus U$) such that
 $\sum_{j\in S_a\setminus U}h_{aj}(u_j)=\theta_b$.
 Return the compatible side, taking the first if neither is compatible.
\end{enumerate}
Because $c^{(1)}$ and $c^{(2)}$ are zero outside $U$, the chosen check $a$ meets $U$.
Since $S_a$ is a clique, every $U\cup\{j\}$ is connected. Since $c^{(1)}$ and $c^{(2)}$
differ at every qubit of $U$, we have $|c^{(1)}|_U+|c^{(2)}|_U\ge|U|$, so at
$|U|=h_q=2\nu_q+1$ at least one side exceeds $\nu_q$ and the recursion
terminates at depth at most $h_q-1<q$. Moreover, at most one side can be
compatible with check $a$ in Step~4 (as outlined above and verified in Lemma~\ref{lem:root}),
so $\mathsf{Compare}_q(U,c^{(1)},c^{(2)})$ is well defined and depends only on
$(U,c^{(1)},c^{(2)})$ for given $q$ and $\sigma$, independently of the order
in which qubits were added to $U$. Let $\widehat c_i^{(q)}$ be the resulting
label at qubit $i$ and $\widehat c^{(q)}=(\widehat c_1^{(q)},\ldots,\widehat c_n^{(q)})$.

Algorithm~1 summarizes the resulting conceptual scale-by-scale decoder. Recomputing all $n$ qubits at every scale would already be exact, but a single distant error cluster failing at scale $q$ would force recomputing and retesting all $n$ qubits at scale $q+1$ (costing up to $n\,\exp(O(q))$ work). The next two subsections avoid this bottleneck sequentially and in parallel.

\begin{center}
\begin{minipage}{0.96\linewidth}
\footnotesize
\renewcommand{\arraystretch}{1.15}
\begin{tabular}{@{}p{\linewidth}@{}}
\toprule
\textbf{Algorithm 1: IDLS decoder (conceptual scale-$q$ form)} \\
\midrule
\textbf{Input:} Check map $H$ and valid syndrome $\sigma$. \quad \textbf{Output:} Minimum-weight correction $c_{\min}(\sigma)$. \\
1:\ \textbf{for} $q = 1, 2, \ldots, n+1$ \textbf{do} \\
2:\ \quad \textbf{for each} qubit $i\in[n]$ \textbf{do} \hfill \textit{(Local search, Appendix~\ref{sec:candidate})} \\
3:\ \qquad \textbf{if} the component of $i$ in $\mathcal G$ has $<q$ qubits \textbf{then} solve that component directly for $\widehat c_i^{(q)}$ \\
4:\ \qquad \textbf{else} initialize $w\gets I$; sequentially set $w\gets\mathsf{Compare}_q(\{i\},w,L)$ for $L\in\{X,Z,Y\}$; set $\widehat c_i^{(q)}\gets w$ \\
5:\ \quad \textbf{if} $\widehat c^{(q)}$ passes all scale-$q$ local checks $\mathcal T_q$ \textbf{then return} $\widehat c^{(q)}$ \hfill \textit{(Fast verification, Appendix~\ref{sec:tests})} \\
\midrule
\textbf{Subroutine} $\mathsf{Compare}_q(U,c^{(1)},c^{(2)})$ \hfill \textit{(cluster $U$; $c^{(1)},c^{(2)}$ disagree everywhere on $U$; cap $\nu_q=\lfloor(q-1)/2\rfloor$)} \\
1:\ \textbf{if} either side has weight $>\nu_q$ on $U$ \textbf{then return} the other side (or $c^{(1)}$ if both exceed $\nu_q$) \\
2:\ \textbf{if} $c^{(1)}$ and $c^{(2)}$ induce the same parity on every check \textbf{then return} the preferred side on $U$ \\
3:\ Pick the first check $a$ where their parities differ; \textbf{if} $a$ has no qubit outside $U$ \textbf{then return} the side matching $\sigma_a$ \\
4:\ \textbf{for each} unassigned qubit $j$ of check $a$ \textbf{do} \\
5:\ \quad Keep all four labels $\{I,X,Z,Y\}$ as initially surviving candidates for each side at $j$ \\
6:\ \quad \textbf{for each} pair of labels $(u,v)\in\{I,X,Z,Y\}^2$ on $j$ giving opposite parities to check $a$ \textbf{do} \\
7:\ \qquad Independently call $\mathsf{Compare}_q$ on $U\cup\{j\}$ with those labels; mark the losing label at $j$ for deletion \\
8:\ \quad Remove all marked labels at $j$ simultaneously \\
9:\ \textbf{return} the unique side that can choose surviving labels on check $a$ to match $\sigma_a$ (or $c^{(1)}$ if neither) \\
\bottomrule
\end{tabular}
\end{minipage}
\end{center}

\subsection{Sequential implementation}\label{sec:seq-alg}
Write $\mathcal N_r(\Omega)$ for the closed distance-$r$ neighborhood of
$\Omega\subseteq V$ in $\mathcal G$. The sequential decoder advances one scale at a time
($q\to q+1$), recomputing labels and retesting only near failed tests, while maintaining the exact invariant that at every reached scale $q$ its stored candidate equals $\widehat c^{(q)}$ at all $n$ qubits (proved in Lemma~\ref{lem:jump}). Three choices govern the incremental update:
(1)~Rather than taking the union of all failed test supports (which could expand exponentially around errors), we build a \emph{greedy hitting set} $\mathcal H_q$ of pairwise-disjoint failed supports; any region avoiding $\mathcal H_q$ cannot contain a failed scale-$q$ test, while disjointness keeps $|\mathcal H_q|$ linear in the number of bad qubits (Lemma~\ref{lem:hit}).
(2)~Computing $\widehat c_i^{(q+1)}$ depends only on clusters $U\ni i$ of size at most $q+1$ together with incident checks $S_a$ (total size at most $q+d_{\mathrm c}$, hence distance at most $q+d_{\mathrm c}-1$ from $i$); qubits outside $\mathcal R_{q+1}=\mathcal N_{q+d_{\mathrm c}-1}(\mathcal H_q)$ therefore have all scale-$q$ tests passing locally and keep $\widehat c_i^{(q+1)}=\widehat c_i^{(q)}$.
(3)~Any scale-$(q+1)$ test whose support meets neither the changed qubits $\mathcal U_{q+1}$ nor $\mathcal H_q$ sees unchanged labels on a region that passed all scale-$q$ tests, so it passes automatically by Lemma~\ref{lem:cert}; hence only roots in $\mathcal A_{q+1}=\mathcal U_{q+1}\cup\mathcal H_q$ need testing.
\begin{enumerate}
 \item \textbf{Initialize.} Set $q=1$ and initialize the recomputation set
 and the set of active test roots to $\mathcal R_1=\mathcal A_1=V$.
 Compute $\widehat c_i^{(1)}$ for every $i\in\mathcal R_1$ (since $\nu_1=0$, every singleton comparison returns $I$, so $\widehat c^{(1)}\equiv 0$ immediately in $O(n)$ time).
 \item \textbf{Test and build a greedy hitting set.} At scale $q$,
 initialize $\mathcal H_q=\varnothing$. Iterate over active roots
 $i\in\mathcal A_q$ in increasing index order, enumerating in the canonical order (Appendix~\ref{sec:space}) all tests in $\mathcal T_q$ whose support
 contains $i$ (incident checks for~(i), connected sets $U\ni i$ of size
 $q\le|U|\le 2q-1$ for~(ii), and connected sets $U\ni i$ of size
 $1\le|U|<q$ with zero-syndrome changes for~(iii)). Whenever a test
 with support $U$ fails and $U\cap\mathcal H_q=\varnothing$, add all
 qubits of $U$ to $\mathcal H_q$ (encountering the same failed support again from another active root is harmless, since it then already meets $\mathcal H_q$).
 \item \textbf{Stop on certification.} If $\mathcal H_q=\varnothing$,
 return $\widehat c^{(q)}$.
 \item \textbf{Expand and update to scale $q+1$.} Otherwise, form the
 recomputation set by a standard multi-source breadth-first search of
 radius $q+d_{\mathrm c}-1$ starting from $\mathcal H_q$,
 \begin{equation}\label{eq:recompute}
  \mathcal R_{q+1}=\mathcal N_{q+d_{\mathrm c}-1}(\mathcal H_q).
 \end{equation}
 Recompute $\widehat c_i^{(q+1)}$ for every $i\in\mathcal R_{q+1}$, keeping
 $\widehat c_i^{(q+1)}=\widehat c_i^{(q)},\ \forall i\notin\mathcal R_{q+1}$. Record the
 set of changed qubits
 $\mathcal U_{q+1}=\{i\in\mathcal R_{q+1}:\widehat c_i^{(q+1)}\ne\widehat c_i^{(q)}\}$,
 set the new active test roots
 \begin{equation}\label{eq:active-roots}
  \mathcal A_{q+1}=\mathcal U_{q+1}\cup\mathcal H_q,
 \end{equation}
 replace $q$ by $q+1$, and return to Step~2.
\end{enumerate}

\subsection{Parallel implementation}\label{sec:par-alg}
In the parallel setting (a synchronous shared-memory machine with $n^{O(1)}$ processors, $O(1)$-fan-in elementary operations, and exclusive writes per stage, matching the lower-bound model of Appendix~\ref{sec:lower}), stepping through scales $q=1,2,\ldots$ sequentially would waste synchronization rounds. Instead, we jump directly to a logarithmic target scale $q_\ast=\Theta(\log n)$ so that evaluating $\widehat c^{(q_\ast)}$ and all tests $\mathcal T_{q_\ast}$ still takes $O(\log n)$ parallel steps and $n^{O(1)}$ memory, while the probability of failing at scale $q_\ast$ drops below $n^{-2}$---small enough to pay for a full-block sequential fallback (Appendix~\ref{sec:end}).
Before reading the syndrome, choose the logarithmic target scale
\begin{equation}\label{eq:parallel-scale}
 q_\ast=\min\bigl\{n+1,\ 64\lceil\log_2 n\rceil\bigr\},
\end{equation}
where the factor $64$ ensures $2^{q_\ast/32}\ge n^2$ whenever $q_\ast\le n$.
\begin{enumerate}
 \item \textbf{Compute $\widehat c^{(q_\ast)}$ in parallel.} From every qubit $i\in V$
 simultaneously, run a breadth-first search truncated at $q_\ast$ vertices.
 If the component of $i$ has fewer than $q_\ast$ vertices, enumerate all
 assignments on the component in parallel and use a binary-tree reduction
 to select the preferred minimum-weight feasible assignment. Take its label at $i$.
 Otherwise, to synchronize the computation across all levels with static $n^{O(1)}$ memory allocation, construct a dynamic-programming table indexing all triples
 $(U,c^{(1)},c^{(2)})$ with $U\ni i$ connected, $|U|\le h_{q_\ast}$, and
 $c^{(1)}_j\ne c^{(2)}_j,\ \forall j\in U$, evaluate $\mathsf{Compare}_{q_\ast}$ bottom-up from
 $|U|=h_{q_\ast}$ down to $|U|=1$, and read off $\widehat c_i^{(q_\ast)}$ from the at most
 three singleton comparisons (Appendix~\ref{sec:end}).
 \item \textbf{Test $\widehat c^{(q_\ast)}$ and decide once.} Enumerate all scale-$q_\ast$
 tests from all $n$ roots in parallel and compute a single global OR of
 all failure flags. If the OR is zero, return $\widehat c^{(q_\ast)}$.
 \item \textbf{Continue sequentially on failure.} If the OR is one,
 iterate sequentially over scales $q+1=q_\ast+1,\ldots,n+1$.
 At each scale compute $\widehat c^{(q+1)}$ at all $n$ qubits and run all
 scale-$(q+1)$ tests from all $n$ roots by depth-first search,
 returning the first correction that passes all tests.
\end{enumerate}

\proofappendix{Correctness and expected running time}%
  {Theorem~\ref*{thm:main}}\label{sec:proof-main}
This appendix proves Theorem~\ref{thm:main} in four stages. Appendix~\ref{sec:exact} establishes deterministic correctness and termination: local tests certify optimality inside any region (Lemma~\ref{lem:cert}), $\mathsf{Compare}_q$ recovers any locally sparse, locally optimal reference assignment (Lemma~\ref{lem:root}), and the sequential decoder's incremental update preserves $\widehat c^{(q)}$ exactly (Lemma~\ref{lem:jump}). Appendix~\ref{sec:dense} bridges optimization outputs to physical noise by counting clusters (Lemma~\ref{lem:tail}) and mapping dense clusters of $c_{\min}(\sigma)$ to physical-error witnesses whose weights decay exponentially in $q$ (Lemma~\ref{lem:witness}). Appendix~\ref{sec:space} bounds the sequential decoder's active sets by these bad qubits (Lemma~\ref{lem:hit}), determines the noise threshold $p_{\mathrm{time}}$, and proves the sequential $O(n)$ time and memory bounds. Finally, Appendix~\ref{sec:end} analyzes the logarithmic-depth parallel DP implementation (Lemma~\ref{lem:par-scale}) and bounds its rare sequential fallback.

\subsection{Local certification and single-step invariance}\label{sec:exact}
We now prove the deterministic correctness and termination of both decoders in Theorem~\ref{thm:main}.
Passing all local tests certifies that the candidate is the minimum-weight
correction $c_{\min}(\sigma)$. To justify skipping qubits and tests when advancing
from scale $q$ to $q+1$, we establish a local version of the certificate
inside arbitrary subsets $\Omega\subseteq V$ (Lemma~\ref{lem:cert}), prove exactness of $\mathsf{Compare}_q$ relative to an arbitrary locally sparse reference assignment (Lemma~\ref{lem:root}), and combine the two to verify single-step invariance of the sequential decoder (Lemma~\ref{lem:jump}).

\begin{lemma}\label{lem:cert}
If all scale-$q$ tests inside $\Omega\subseteq V$ pass on a correction $c$,
then every connected $U\subseteq\Omega$ of size at least $q$ satisfies
$2|c|_U<|U|$, and $c$ is preferred to $c+z$ for every nonzero $z$ supported in
$\Omega$ with $Hz=0$. Consequently, all scale-$q'$ tests inside $\Omega$
pass on the same correction $c$ for every $q'\ge q$. In particular, passing
all scale-$q$ tests globally ($\Omega=V$) certifies $c=c_{\min}(\sigma)$.
\end{lemma}
\begin{proof}
We proceed in three steps: first we rule out dense clusters of size at least $q$ inside $\Omega$ by decomposing a minimum-size counterexample around a spanning-tree sink into positive-score branches; next we split any zero-syndrome change $z$ into connected components and apply them one at a time to compare corrections of equal weight; finally we deduce monotonicity in $q'$ and global optimality.

First, to rule out large dense clusters, assign score $+1$ to every qubit where $c$ is nonzero and score $-1$ to
every qubit where $c$ is zero, so the total score of a set $U$ is
$2|c|_U-|U|$. Suppose for contradiction that some connected subset of
$\Omega$ of size at least $q$ has nonnegative score, and pick such a
subset $U_0\subseteq\Omega$ of minimum size. By test~(ii), $|U_0|\ge 2q$.

Choose a spanning tree of $U_0$. Removing any tree edge partitions $U_0$
into two connected subtrees $B_1,B_2$. They cannot both have size at
least $q$, since minimality of $U_0$ would force both $B_1$ and $B_2$ to
have strictly negative score, contradicting the nonnegative score of
$U_0=B_1\cup B_2$. Nor can both have size below $q$, since $|U_0|\ge 2q$.
Hence every tree edge separates a small side (size $<q$) from a large
side (size $\ge q$). Orient each tree edge from its small side toward
its large side. Because the tree is finite and acyclic, following
directed edges must reach a vertex $u\in U_0$ with out-degree zero (a sink).
Every branch $B$ obtained by deleting $u$ from the spanning tree is the
small side of the tree edge joining it to $u$, so $1\le|B|\le q-1$ and its
complement $U_0\setminus B$ is connected of size at least $q$ and strictly
smaller than $|U_0|$. By minimality of $U_0$, the integer score of $U_0\setminus B$ is at
most $-1$, whereas $U_0$ has nonnegative score. Hence every branch $B$ has
score equal to $\mathrm{score}(U_0)-\mathrm{score}(U_0\setminus B)\ge 0-(-1)=+1$.

For $q=1$ no branch can satisfy $1\le|B|\le q-1=0$, contradicting
$|U_0|\ge 2$. For $q\ge 2$, start with $U'=\{u\}$ (score $\ge -1$) and
adjoin whole branches one by one until $|U'|$ first reaches at least $q$.
Since $|U_0|\ge 2q$ and each branch has size at most $q-1$, at least one
branch is added, and the final addition raises $|U'|$ from at most $q-1$
to at most $2q-2\le 2q-1$. Because $u$ has score at least $-1$ and each
added branch has score at least $+1$, the connected set $U'\subseteq\Omega$
has nonnegative score and size $q\le|U'|\le 2q-2$, contradicting
test~(ii). Thus $2|c|_U<|U|$ for every connected $U\subseteq\Omega$
of size at least $q$.

Second, to verify local optimality, let $z\ne 0$ have $\supp(z)\subseteq\Omega$ and $Hz=0$, and split
$\supp(z)$ into connected components $U_1,\ldots,U_r$ in the check-connectivity
graph $\mathcal G$. Because every check support is a clique, each check intersects at
most one component $U_j$, so each restriction $z^{(j)}=z|_{U_j}$ satisfies
$Hz^{(j)}=0$ and $\supp(z^{(j)})=U_j$. If $|U_j|<q$, test~(iii) implies
that $c$ is preferred to $c+z^{(j)}$. If $|U_j|\ge q$, the first part gives
$2|c|_{U_j}<|U_j|$. Changing every qubit of $U_j$ turns all
$|U_j|-|c|_{U_j}$ zero qubits into nonzero labels while turning at most
$|c|_{U_j}$ nonzero qubits to zero, so
$|c+z^{(j)}|-|c|\ge|U_j|-2|c|_{U_j}>0$ and again $c$ is preferred to $c+z^{(j)}$.
Because components of size $<q$ may preserve the weight while yielding a less preferred correction, we add $z^{(1)},\ldots,z^{(r)}$ one component at a time rather than summing weights alone. Set $c^{[0]}=c$ and $c^{[t]}=c+\sum_{j=1}^{t}z^{(j)}$ for $1\le t\le r$
(so $c^{[r]}=c+z$). Because $U_1,\ldots,U_r$ are pairwise disjoint,
$c^{[t-1]}$ and $c^{[t]}=c^{[t-1]}+z^{(t)}$ agree with $c$ and $c+z^{(t)}$
respectively on $U_t$ and coincide outside $U_t$. Since identical
extension outside $U_t$ preserves the preference, $c^{[t-1]}$ is
preferred to $c^{[t]}$ for every $t$. By transitivity, $c$ is
preferred to $c+z$.

Finally, for any $q'\ge q$, the same correction $c$ automatically satisfies scale-$q'$
tests~(i)--(iii) inside $\Omega$. Test~(i) is unchanged, test~(ii)
follows from $2|c|_U<|U|$ for all connected $U\subseteq\Omega$ with
$|U|\ge q'\ge q$, and test~(iii) follows because $c$ is preferred to $c+z$ for every
nonzero zero-syndrome vector $z$ supported in $\Omega$. Globally ($\Omega=V$),
test~(i) gives $Hc=\sigma$, and every other feasible correction $c'$ has
$z=c'+c\ne 0$ with $Hz=0$. Thus $c$ is preferred to $c'$ and hence $c=c_{\min}(\sigma)$.
\end{proof}

Next we analyze $\mathsf{Compare}_q$. We state the exactness condition for an abstract reference assignment $c_{\mathrm{ref}}$ rather than directly for $c_{\min}(\sigma)$ because we invoke it twice: with $c_{\mathrm{ref}}=\widehat c^{(q)}$ to prove cross-scale invariance in Lemma~\ref{lem:jump}, and with $c_{\mathrm{ref}}=c_{\min}(\sigma)$ to prove local exactness outside dense regions in Lemma~\ref{lem:hit}. Note also that condition~(b) below is phrased in terms of zero-extended syndromes to match Step~1 of $\mathsf{Compare}_q$; by linearity of $H$, another assignment $c'$ on $U$ has the same zero-extended syndrome as $c_{\mathrm{ref}}|_U$ if and only if $z=c'+c_{\mathrm{ref}}|_U$ is a zero-syndrome vector supported in $U$.

\begin{lemma}\label{lem:root}
(i)~In Step~4 of $\mathsf{Compare}_q(U,c^{(1)},c^{(2)})$, at most one side is compatible with check~$a$.
(ii)~Suppose the connected component of qubit $i$ has size at least $q$
and a full assignment $c_{\mathrm{ref}}$ satisfies the following conditions for every
connected $U\ni i$ of size at most $h_q$.
\begin{enumerate}[(a)]
 \item $|c_{\mathrm{ref}}|_U\le\nu_q$,
 \item $c_{\mathrm{ref}}|_U$ is preferred to every other assignment on $U$
 with the same syndrome after zero extension,
 \item every check $a$ meeting $U$ satisfies $(Hc_{\mathrm{ref}})_a=\sigma_a$.
\end{enumerate}
Then $\widehat c_i^{(q)}=(c_{\mathrm{ref}})_i$.
\end{lemma}
\begin{proof}
We first verify part~(i), uniqueness of compatibility in Step~4, for an arbitrary
call $\mathsf{Compare}_q(U,c^{(1)},c^{(2)})$ with differing check $a$ (so $\theta_1\ne\theta_2$).
Suppose both sides were compatible with check~$a$. Then for every
$j\in S_a\setminus U$, both surviving candidate sets $B_j^{(1)}$ and $B_j^{(2)}$
must be nonempty. Pick any $u\in B_j^{(1)}$ and $v\in B_j^{(2)}$. We
must have $h_{aj}(u)=h_{aj}(v)$, because otherwise Step~3
compared the pair $(u,v)$ and deleted the losing label from
its candidate set, so $u$ and $v$ could not both survive.
Hence every label in $B_j^{(1)}\cup B_j^{(2)}$ yields the same parity bit under
$h_{aj}$. Summing that common bit over all $j\in S_a\setminus U$ forces
$\sum_{j\in S_a\setminus U}h_{aj}(u_j)$ to take the same value for
every surviving choice on either side, contradicting $\theta_1\ne\theta_2$.
Thus at most one side can be compatible with check~$a$.

For part~(ii), because Steps~1 and~4 favor the first side when neither side qualifies,
$\mathsf{Compare}_q$ is not symmetric in general. We therefore prove by downward
induction on $|U|=h_q,h_q-1,\ldots,1$ that in every call $\mathsf{Compare}_q(U,c^{(1)},c^{(2)})$
in which \emph{either} $c^{(1)}=c_{\mathrm{ref}}|_U$ (the reference sits on the first side)
\emph{or} $c^{(2)}=c_{\mathrm{ref}}|_U$ (the reference sits on the second side), the
reference side wins.

For the base case $|U|=h_q=2\nu_q+1$, since $c^{(1)}$ and $c^{(2)}$ differ at every
qubit of $U$, we have $|c^{(1)}|_U+|c^{(2)}|_U\ge|U|=2\nu_q+1$. By~(a), the
reference side has weight at most $\nu_q$, forcing the opponent to have
weight at least $\nu_q+1>\nu_q$, so Step~1 returns the reference side
regardless of which position it occupies.

Now let $1\le|U|<h_q$ and assume the claim holds for size $|U|+1$.
In Step~1, condition~(a) keeps the reference side within $\nu_q$, so if
the opponent exceeds $\nu_q$ the reference side wins immediately. If
neither side exceeds $\nu_q$ and $Hc^{(1)}=Hc^{(2)}$, then $c^{(1)}$ and $c^{(2)}$ are distinct
assignments on $U$ with the same zero-extended syndrome (regardless of
whether any feasible completion outside $U$ exists). By condition~(b),
$c_{\mathrm{ref}}|_U$ is preferred to the other assignment, so Step~1 returns the reference side.

Otherwise Step~2 selects the smallest-index check $a$ with
$(Hc^{(1)})_a\ne(Hc^{(2)})_a$. Because $(Hc_{\mathrm{ref}})_a=\sigma_a$ by~(c), the reference side
$c^{(b)}=c_{\mathrm{ref}}|_U$ ($b\in\{1,2\}$) satisfies
\begin{equation}
 \theta_b=\sigma_a+(H(c_{\mathrm{ref}}|_U))_a=\sum_{j\in S_a\setminus U}h_{aj}((c_{\mathrm{ref}})_j).
\end{equation}
If $S_a\setminus U=\varnothing$, then $\theta_b=0$ while the opponent
has $\theta_{3-b}=1$, so Step~2 returns the reference side.
Otherwise, for each $j\in S_a\setminus U$, the reference label $(c_{\mathrm{ref}})_j$ could
be deleted from $B_j^{(b)}$ in Step~3 only if the reference side lost some
recursive call on the connected set $U\cup\{j\}$ (of size $|U|+1\le h_q$)
in which it is extended to $c_{\mathrm{ref}}|_{U\cup\{j\}}$ (recall that Step~3 pairs only opposite-parity labels $(u,v)$, which automatically satisfy $u\ne v$, so the two sides still disagree everywhere on $U\cup\{j\}$). By the induction hypothesis
(covering both positions), the reference side wins every such call, so
$(c_{\mathrm{ref}})_j\in B_j^{(b)}$ survives for every $j\in S_a\setminus U$. The tuple
$((c_{\mathrm{ref}})_j)_{j\in S_a\setminus U}$ witnesses that the reference side is
compatible with check~$a$. By the uniqueness proved in part~(i), the opponent
is not compatible with check~$a$, so Step~4 returns the reference side.

Since the connected component of $i$ has size at least $q$, $\widehat c_i^{(q)}$ is computed via $\mathsf{Compare}_q$ rather than exhaustive search. Applying the result at $|U|=1$ ($U=\{i\}$) shows that in the sequential
pairwise comparisons of singleton labels at $i$, the label $(c_{\mathrm{ref}})_i$ beats
its opponent whenever it enters (as first or second side) and defeats
every subsequent label, yielding $\widehat c_i^{(q)}=(c_{\mathrm{ref}})_i$.
\end{proof}

\begin{lemma}\label{lem:jump}
For any $q\ge 1$, suppose the sequential decoder enters scale $q$ with
the exact candidate correction $\widehat c^{(q)}$, and its test pass from the active test roots $\mathcal A_q$
produces a hitting set $\mathcal H_q$ that intersects the support of every
test in $\mathcal T_q^{\mathrm{fail}}(\widehat c^{(q)})$. Then the update to scale $q+1$ in
Appendix~\ref{sec:seq-alg} (with recomputation set $\mathcal R_{q+1}=\mathcal N_{q+d_{\mathrm c}-1}(\mathcal H_q)$, changed qubits $\mathcal U_{q+1}=\{i\in\mathcal R_{q+1}:\widehat c_i^{(q+1)}\ne\widehat c_i^{(q)}\}$,
and active roots $\mathcal A_{q+1}=\mathcal U_{q+1}\cup\mathcal H_q$) reproduces the
exact candidate $\widehat c^{(q+1)}$ at all $n$ qubits, and the scale-$(q+1)$ test
pass from $\mathcal A_{q+1}$ produces a hitting set $\mathcal H_{q+1}$
that intersects the support of every test in $\mathcal T_{q+1}^{\mathrm{fail}}(\widehat c^{(q+1)})$.
\end{lemma}
\begin{proof}
We verify three claims in order: (1)~every qubit outside $\mathcal R_{q+1}$ is separated from all failed scale-$q$ tests up to cluster size $q+d_{\mathrm c}$; (2)~by Lemmas~\ref{lem:cert} and~\ref{lem:root} (with $c_{\mathrm{ref}}=\widehat c^{(q)}$), skipping such qubits still reproduces $\widehat c^{(q+1)}$ everywhere; (3)~every scale-$(q+1)$ test avoiding $\mathcal A_{q+1}$ passes automatically, so $\mathcal H_{q+1}$ hits all failures at scale $q+1$.

First, we show that for any qubit $i\notin\mathcal R_{q+1}=\mathcal N_{q+d_{\mathrm c}-1}(\mathcal H_q)$,
no connected set $U'\ni i$ of size $|U'|\le q+d_{\mathrm c}$ can contain the
support $U$ of a test in $\mathcal T_q^{\mathrm{fail}}(\widehat c^{(q)})$. Indeed, every such $U$ meets $\mathcal H_q$.
If $U\subseteq U'$, picking $u\in U\cap\mathcal H_q\subseteq U'$ gives
$\dist(i,u)\le|U'|-1\le q+d_{\mathrm c}-1$ by connectivity of $U'$, contradicting
$i\notin\mathcal N_{q+d_{\mathrm c}-1}(\mathcal H_q)$. Consequently, all scale-$q$ tests
inside any connected $U'\ni i$ of size at most $q+d_{\mathrm c}$ pass on $\widehat c^{(q)}$.

Second, let $i\notin\mathcal R_{q+1}$. If the connected component $U_0$ of $i$
has size less than $q+1$, then $|U_0|\le q<q+d_{\mathrm c}$ and every check touching
$U_0$ lies inside $U_0$. Thus test~(i) inside $U_0$ shows that $\widehat c^{(q)}|_{U_0}$ is
feasible on $U_0$, and Lemma~\ref{lem:cert} on $U_0$ shows that $\widehat c^{(q)}$ is preferred to $\widehat c^{(q)}+z$
for every nonzero zero-syndrome vector $z$ supported in $U_0$. Hence $\widehat c^{(q)}|_{U_0}$ is
the preferred minimum-weight feasible assignment on $U_0$,
giving $\widehat c_i^{(q+1)}=\widehat c_i^{(q)}$.

If instead the component of $i$ has size at least $q+1$, we apply
Lemma~\ref{lem:root} at scale $q+1$ with reference assignment $c_{\mathrm{ref}}=\widehat c^{(q)}$.
Let $U\ni i$ be any connected set of size at most $h_{q+1}\le q+1$.
\begin{itemize}
 \item For \emph{condition~(a)}, extend $U$ inside the component to a
 connected set $U'\supseteq U$ of size $|U'|=q+1\le q+d_{\mathrm c}$. Applying
 Lemma~\ref{lem:cert} to $U'$ yields $2|\widehat c^{(q)}|_{U'}<q+1$, so
 $|\widehat c^{(q)}|_U\le|\widehat c^{(q)}|_{U'}\le\lfloor q/2\rfloor=\nu_{q+1}$.
 \item For \emph{condition~(b)}, since $|U|\le q+1\le q+d_{\mathrm c}$,
 Lemma~\ref{lem:cert} on $U$ shows that $\widehat c^{(q)}$ is preferred to $\widehat c^{(q)}+z$ for every nonzero
 zero-syndrome vector $z$ supported in $U$. Any other assignment $c'$ on $U$
 with the same zero-extended syndrome differs by $z=c'+\widehat c^{(q)}|_U$ supported
 in $U$ with $Hz=0$. Since identical extensions preserve the preference,
 $\widehat c^{(q)}|_U$ is preferred to $c'$.
 \item For \emph{condition~(c)}, let $a$ be any check meeting $U$. The union
 $U'=U\cup S_a$ is connected of size at most
 $|U|+|S_a|-1\le(q+1)+d_{\mathrm c}-1=q+d_{\mathrm c}$, so check~$a$ passed test~(i) on $\widehat c^{(q)}$
 and $(H\widehat c^{(q)})_a=\sigma_a$.
\end{itemize}
Lemma~\ref{lem:root} therefore gives $\widehat c_i^{(q+1)}=\widehat c_i^{(q)},\ \forall i\notin\mathcal R_{q+1}$, so the updated candidate equals $\widehat c^{(q+1)}$
everywhere.

Third, consider any scale-$(q+1)$ test with support $\Omega$ that is not
examined during the test pass from $\mathcal A_{q+1}=\mathcal U_{q+1}\cup\mathcal H_q$.
Then $\Omega\cap\mathcal U_{q+1}=\varnothing$, so
$\widehat c^{(q+1)}|_\Omega=\widehat c^{(q)}|_\Omega$, and $\Omega\cap\mathcal H_q=\varnothing$,
so $\Omega$ contains no support of a test in $\mathcal T_q^{\mathrm{fail}}(\widehat c^{(q)})$. Hence all
scale-$q$ tests inside $\Omega$ passed on $\widehat c^{(q)}$. By Lemma~\ref{lem:cert}
applied to $\Omega$, all scale-$(q+1)$ tests inside $\Omega$ pass on
$\widehat c^{(q)}$, and therefore also on $\widehat c^{(q+1)}$ (since tests~(i)--(iii) on
$\Omega$ depend only on the restriction to $\Omega$). Thus the support of every
test in $\mathcal T_{q+1}^{\mathrm{fail}}(\widehat c^{(q+1)})$ intersects $\mathcal A_{q+1}$. Each such test is encountered
in the test pass from $\mathcal A_{q+1}$, so its support is hit by the
greedy hitting set $\mathcal H_{q+1}$.
\end{proof}

By induction from $q=1$ ($\mathcal R_1=\mathcal A_1=V$), at every scale
$q$ reached by the sequential decoder the candidate correction equals $\widehat c^{(q)}$,
and $\mathcal H_q=\varnothing$ holds if and only if $\mathcal T_q^{\mathrm{fail}}(\widehat c^{(q)})=\varnothing$,
in which case Lemma~\ref{lem:cert} certifies $\widehat c^{(q)}=c_{\min}(\sigma)$.
Likewise, the parallel decoder evaluates $\widehat c^{(q_\ast)}$ and all tests $\mathcal T_{q_\ast}$ directly (and, on fallback, evaluates $\widehat c^{(q)}$ and $\mathcal T_q$ across all $n$ qubits for $q=q_\ast+1,\ldots,n+1$), so passing at any scale certifies $\widehat c^{(q)}=c_{\min}(\sigma)$ by Lemma~\ref{lem:cert}.
At $q=n+1$, every connected component of the check-connectivity graph has fewer than $n+1$
vertices, so the exact candidate $\widehat c^{(n+1)}$ equals the preferred minimum-weight feasible assignment on every component; density test~(ii) is vacuous, all scale-$(n+1)$ tests pass ($\mathcal H_{n+1}=\varnothing$), and the component assignments assemble to $c_{\min}(\sigma)$. Both implementations
therefore terminate with $c_{\min}(\sigma)$ on every valid
syndrome.

\subsection{Physical-error witnesses}\label{sec:dense}
Let $e$ represent the physical error and $E=\supp(e)$ its support. Under local stochastic noise of strength $p$, the random set $E$ satisfies
\begin{equation}\label{eq:app-noise}
 \Pr(F\subseteq E)\le p^{|F|},\qquad \forall F\subseteq V.
\end{equation}
As we show in Appendix~\ref{sec:space}, our algorithm's running time is governed by clusters of size at least $q$ that are dense for the minimum-weight correction $c_{\min}(\sigma)$. Because $c_{\min}(\sigma)$ is a global function of the syndrome rather than the raw physical error $e$, we cannot apply~\eqref{eq:app-noise} directly to $\supp(c_{\min})$. Instead, we first bound the number of connected sets containing a given qubit via a canonical BFS tree encoding (Lemma~\ref{lem:tail}), then use a local exchange inequality between $c_{\min}$ and $e$ to translate every dense cluster of $c_{\min}$ into a sample-independent family of physical-error witnesses $F\subseteq E$, and finally bound the resulting weighted sum (Lemma~\ref{lem:witness}). Set
\begin{equation}\label{eq:constants}
 \mu=\begin{cases}
 2,&\Delta=2,\\
 (\Delta-1)^{\Delta-1}/(\Delta-2)^{\Delta-2},&\Delta\ge3,
 \end{cases}
\end{equation}
which arises below by optimizing a binomial tail bound for connected sets.

\begin{lemma}\label{lem:tail}
At most $2\mu^t$ connected sets of size $t$ contain a given qubit, and
there are at most $\min\{1,2/t\}n\mu^t$ such sets in the whole graph.
\end{lemma}
\begin{proof}
Choose an ordering of the incident edges at every vertex. Encode the
canonical breadth-first spanning tree of a connected $t$-set rooted at a
given qubit by listing one bit for each incident edge in breadth-first
discovery order---writing $1$ if the edge is a tree edge discovering a new vertex of the set, and $0$ otherwise (for non-tree edges, edges outside the set, or zero-padding when the vertex degree is below $\Delta$)---with $\Delta$ bits at the root and $\Delta-1$ bits at
each subsequent vertex (omitting the edge back to the parent).
Decoding the bitstring in breadth-first order from the root (enqueuing the endpoint of each $1$-bit) uniquely recovers both the $t$-set and its spanning tree; we reuse this encoding algorithmically in Appendices~\ref{sec:space} and~\ref{sec:end}. Each string has
length $(\Delta-1)t+1$ with $t-1$ ones. Bounding the $u^{t-1}$ term of
$(1+u)^{(\Delta-1)t+1}$ with the minimizing choice $u=1$ if $\Delta=2$ and $u=1/(\Delta-2)$
otherwise (which satisfies $u(1+u)\le 2$) gives
\begin{equation}\label{eq:count}
 \binom{(\Delta-1)t+1}{t-1}
 \le u(1+u)\left(\frac{(1+u)^{\Delta-1}}{u}\right)^t
 \le 2\mu^t .
\end{equation}
Summing over all $n$ roots counts each $t$-set $t$ times, yielding
$2n\mu^t/t$ for $t\ge 2$. For $t=1$ there are $n$ singletons. (For a
whole-graph count, see also~\cite{FawziGrospellierLeverrier}.)
\end{proof}

We abbreviate $c_{\min}(\sigma)$ to $c_{\min}$ when the syndrome is clear and write $R=\supp(c_{\min})$. On each connected component $U_0$
of $E\cup R$, replacing $c_{\min}$ by $e$ preserves the syndrome because each
check meets at most one component and $H(e+c_{\min})=0$. Minimality of $c_{\min}$
therefore gives
\begin{equation}\label{eq:exchange}
 |R\cap U_0|\le |E\cap U_0|,\qquad |U_0|\le 2|E\cap U_0|.
\end{equation}

To bound the running time, we need an estimate for a \emph{given qubit} $i$. Let
$\mathcal W_q$ be the union of all connected sets of size at least $q$ that
are dense for $c_{\min}$. If $i\in\mathcal W_q$, choose such a dense set $U\ni i$
and let $J_0$ be the union of all connected components of $E\cup R$ that meet $U$. The
resulting connected set $J=J_0\cup U$ consists of these components together with
the remaining qubits $U\setminus J_0$ (which contain no qubits of $E$ or $R$, so $R\cap U\subseteq J_0$ and $E\cap J=E\cap J_0$). The physical errors $F=E\cap J$ witness
membership in $\mathcal W_q$. With $j=|F|$, summing~\eqref{eq:exchange} over
the adjoined components gives $|R\cap U|\le |R\cap J_0|\le j$ and $|J_0|\le 2j$, while density of $U$ gives $|U|-|R\cap U|\le |R\cap U|\le j$; hence
\begin{equation}\label{eq:witness}
 q\le |U|\le 2|R\cap U|\le 2j,\qquad
 |J|=|J_0|+|U\setminus J_0|\le 2j+|U|-|R\cap U|\le 3j .
\end{equation}
The witness $F$ need not contain $i$ itself. For each $i$ and $q$, let
$\mathfrak W_{i,q}$ collect all sets $F$ arising this way as the error
pattern and $U$ vary. This family does not depend on the sampled error, and
\begin{equation}\label{eq:witness-event}
 \{i\in\mathcal W_q\}\subseteq\bigcup_{F\in\mathfrak W_{i,q}}\{F\subseteq E\}.
\end{equation}

In the next lemma, we include a slack factor $\eta>1$ in the weighted witness sum~\eqref{eq:root-tail}; this extra margin will be used for the runtime tail bounds in Appendix~\ref{sec:proof-tail}, while immediately yielding the probability bound~\eqref{eq:tail} since $p<\eta p$.
\begin{lemma}\label{lem:witness}
Let $\gamma,\eta>1$ satisfy $(27/4)\mu^3\eta p\gamma^2\le 1$ and set $C_0=4/(1-\gamma^{-2})$. For every qubit $i$ and scale $q$,
\begin{equation}\label{eq:root-tail}
 \sum_{F\in\mathfrak W_{i,q}}(\eta p)^{|F|}\le C_0\gamma^{-q}.
\end{equation}
Consequently,
\begin{equation}\label{eq:tail}
 \Pr(i\in\mathcal W_q)\le C_0\gamma^{-q},\qquad
 \E|\mathcal W_q|\le C_0 n\gamma^{-q}.
\end{equation}
\end{lemma}
\begin{proof}
By~\eqref{eq:witness}, each witness $F$ of size $j$ lies in a connected set of size at most $3j$ containing $i$, and $j\ge\lceil q/2\rceil$. Lemma~\ref{lem:tail} therefore gives
\begin{equation}\label{eq:witness-count}
 \bigl|\{F\in\mathfrak W_{i,q}:|F|=j\}\bigr|
 \le \sum_{t=j}^{3j}2\mu^t\binom{t}{j}
 \le 4\mu^{3j}\binom{3j}{j}
 \le 4\left(\frac{27}{4}\mu^3\right)^j .
\end{equation}
The last two inequalities follow from $\binom{t}{j}\le\binom{3j}{j}$, $\mu\ge 2$, and $\binom{3j}{j}2^{-j}\le(1+1/2)^{3j}$. Summing over $j$ yields
\begin{equation}\label{eq:witness-sum}
 \sum_{F\in\mathfrak W_{i,q}}(\eta p)^{|F|}
 \le 4\sum_{j\ge\lceil q/2\rceil}\left(\frac{27}{4}\mu^3\eta p\right)^j
 \le 4\sum_{j\ge\lceil q/2\rceil}\gamma^{-2j}
 \le C_0\gamma^{-q}.
\end{equation}
Applying the union bound to~\eqref{eq:witness-event} and using~\eqref{eq:app-noise} with $p^{|F|}\le(\eta p)^{|F|}$ gives the first estimate in~\eqref{eq:tail}. Summing over $i\in V$ gives the second.
\end{proof}

\subsection{Sequential running time and linear memory}\label{sec:space}
We now connect the bad set $\mathcal W_q$ bounded in Appendix~\ref{sec:dense} to the actual work performed by our decoders. Lemma~\ref{lem:hit} bounds all failed tests and the sequential active sets $\mathcal U_{q+1},\mathcal H_q,\mathcal A_{q+1},\mathcal R_{q+1}$ in terms of $|\mathcal W_q|$, using the non-backtracking branching factor $\Delta_{\mathrm{br}}=(d_{\mathrm c}-1)(d_{\mathrm v}-1)$ of shortest paths in $\mathcal G$. We then verify that the noise threshold $p_{\mathrm{time}}$ beats both the search and testing growth rates and prove the sequential bounds of Theorem~\ref{thm:main}.

\begin{lemma}\label{lem:hit}
Set $\Delta_{\mathrm{br}}=(d_{\mathrm c}-1)(d_{\mathrm v}-1)$. For every scale $q\ge 1$:
\begin{enumerate}[(a)]
 \item If $i\notin\mathcal W_q$, then $\widehat c_i^{(q)}=c_{\min,i}$. The support
 of every test in $\mathcal T_q^{\mathrm{fail}}(\widehat c^{(q)})$ intersects $\mathcal W_q$.
 \item Some scale-$q$ test fails on $\widehat c^{(q)}$ if and only if
 $\mathcal W_q\ne\varnothing$. Consequently, whenever $\gamma,\eta>1$ satisfy the hypothesis of Lemma~\ref{lem:witness} with $C_0=4/(1-\gamma^{-2})$,
 \begin{equation}\label{eq:event}
  \Pr(\mathcal T_q^{\mathrm{fail}}(\widehat c^{(q)})\ne\varnothing)
   =\Pr(\mathcal W_q\ne\varnothing)
   \le\frac{\E|\mathcal W_q|}{q}
   \le\frac{C_0 n}{q}\gamma^{-q}.
 \end{equation}
 \item In the sequential decoder of Appendix~\ref{sec:seq-alg}, the changed qubits $\mathcal U_{q+1}$, greedy hitting set $\mathcal H_q$, active test roots $\mathcal A_{q+1}$, and recomputation set $\mathcal R_{q+1}$ satisfy, for every
 scale $q\ge 1$,
 \begin{equation}\label{eq:active-bounds}
 \begin{aligned}
  \mathcal U_{q+1}&\subseteq\mathcal W_q,\qquad
  |\mathcal H_q|\le (2q+d_{\mathrm c})|\mathcal W_q|,\\
  |\mathcal A_{q+1}|&\le (2q+d_{\mathrm c}+1)|\mathcal W_q|,\\
  |\mathcal R_{q+1}|&\le (2q+d_{\mathrm c})\bigl(1+\Delta(q+d_{\mathrm c}-1)\Delta_{\mathrm{br}}^{q+d_{\mathrm c}-2}\bigr)|\mathcal W_q|.
 \end{aligned}
 \end{equation}
\end{enumerate}
\end{lemma}
\begin{proof}
For~(a), if the component of $i$ has fewer than $q$ vertices, exhaustive
search yields $\widehat c_i^{(q)}=c_{\min,i}$. Otherwise, apply Lemma~\ref{lem:root}
at scale $q$ with reference $c_{\min}$. Every connected $U\ni i$ of size at
most $h_q\le q$ extends inside the component to a connected $q$-set
$U'\ni i$. Since $i\notin\mathcal W_q$, we have $2|c_{\min}|_{U'}<q$, hence
$|c_{\min}|_U\le|c_{\min}|_{U'}\le\nu_q$, giving condition~(a) of
Lemma~\ref{lem:root}. For condition~(b), any other assignment $c'$ on $U$ with the same zero-extended syndrome as $c_{\min}|_U$ differs by a zero-syndrome vector $z=c'+c_{\min}|_U$ supported in $U$, so $c_{\min}+z$ is feasible; by optimality of $c_{\min}$ in~\eqref{eq:app-target} and extension invariance of the preference order in Appendix~\ref{sec:tests}, $c_{\min}|_U$ is preferred to $c'$. Condition~(c) holds since $Hc_{\min}=\sigma$. Thus $\widehat c_i^{(q)}=c_{\min,i}$.
Now let $U$ be the support of a test in $\mathcal T_q^{\mathrm{fail}}(\widehat c^{(q)})$.
If $\widehat c^{(q)}|_U\ne c_{\min}|_U$, then some qubit $i\in U$
has $\widehat c_i^{(q)}\ne c_{\min,i}$ and hence $i\in\mathcal W_q$. If $\widehat c^{(q)}|_U=c_{\min}|_U$,
tests~(i) and~(iii) pass on $U$ by feasibility and optimality of $c_{\min}$,
so only density test~(ii) can fail, meaning $U$ is connected of size at
least $q$ and dense for $c_{\min}$; hence $U\subseteq\mathcal W_q$.

For~(b), part~(a) shows that $\mathcal T_q^{\mathrm{fail}}(\widehat c^{(q)})\ne\varnothing$ implies
$\mathcal W_q\ne\varnothing$. Conversely, if all scale-$q$ tests pass on
$\widehat c^{(q)}$, Lemma~\ref{lem:cert} certifies $\widehat c^{(q)}=c_{\min}$ and excludes every
dense connected set of size at least $q$, so $\mathcal W_q=\varnothing$. Since
any nonempty $\mathcal W_q$ contains at least $q$ qubits, Markov's inequality
and~\eqref{eq:tail} give~\eqref{eq:event}.

For~(c), since $\mathcal W_{q+1}\subseteq\mathcal W_q$, any qubit $i\notin\mathcal W_q$
satisfies $\widehat c_i^{(q)}=c_{\min,i}=\widehat c_i^{(q+1)}$, so $\mathcal U_{q+1}\subseteq\mathcal W_q$.
During the scale-$q$ test pass, $\mathcal H_q$ is built by adjoining
pairwise disjoint supports $U_1,\ldots,U_r$ of tests in $\mathcal T_q^{\mathrm{fail}}(\widehat c^{(q)})$.
By part~(a), each $U_j$ intersects $\mathcal W_q$, so $r\le|\mathcal W_q|$. Every
scale-$q$ test support has size at most $\max\{d_{\mathrm c},2q-1\}\le 2q+d_{\mathrm c}$, giving
$|\mathcal H_q|=\sum_{j=1}^r|U_j|\le(2q+d_{\mathrm c})|\mathcal W_q|$ and hence
$|\mathcal A_{q+1}|=|\mathcal U_{q+1}\cup\mathcal H_q|\le(2q+d_{\mathrm c}+1)|\mathcal W_q|$.
Finally, two consecutive edges of a shortest path in the check-connectivity
graph cannot belong to the same check (whose support is a clique). Thus
after the first edge (at most $\Delta$ choices), each subsequent step
has at most $\Delta_{\mathrm{br}}=(d_{\mathrm c}-1)(d_{\mathrm v}-1)\ge 1$ choices, so any closed ball of radius
$h\ge 1$ has size at most
$1+\Delta\sum_{j=0}^{h-1}\Delta_{\mathrm{br}}^j\le 1+\Delta h\Delta_{\mathrm{br}}^{h-1}$. Setting $h=q+d_{\mathrm c}-1$
and summing over $u\in\mathcal H_q$ bounds $|\mathcal R_{q+1}|$ as
in~\eqref{eq:active-bounds}.
\end{proof}

We now verify that the noise threshold $p_{\mathrm{time}}$ in Theorem~\ref{thm:main} suffices for both implementations and for the tail bounds in Appendix~\ref{sec:proof-tail}. As shown in the cost analysis below, computing one label at scale $q$ has exponential base $\gamma_{\mathrm{cmp}}=8(d_{\mathrm c}-1)$ (at most $8$ opposite-parity label pairs per unassigned qubit on a differing check), while testing from one root has exponential base $\gamma_{\mathrm{test}}=\max\{\mu^2,3\mu\}$ (covering density tests up to size $2q-1$ and local-optimality tests up to size $q-1$). Combined with the ball-growth factor $\Delta_{\mathrm{br}}$ in~\eqref{eq:active-bounds} for sequential recomputation, and an extra factor $2^{1/32}$ used in Appendix~\ref{sec:end} so that $2^{q/32}\ge n^2$ cancels the block length on parallel fallback, our running time estimates require parameters $\xi,\gamma$ satisfying
\begin{equation}\label{eq:growth}
 \max\bigl\{\gamma_{\mathrm{cmp}}\Delta_{\mathrm{br}},\ 2^{1/32}\max\{\gamma_{\mathrm{cmp}},\gamma_{\mathrm{test}}\}\bigr\}
 <\xi<\gamma.
\end{equation}
By~\eqref{eq:constants}, $\mu\le\ee\Delta$, so $\gamma_{\mathrm{test}}\le(\ee\Delta)^2$. Since $4(d_{\mathrm v}-1)\le d_{\mathrm v}^2$, we also have $\gamma_{\mathrm{cmp}}\le\gamma_{\mathrm{cmp}}\Delta_{\mathrm{br}}\le 2\Delta^2$. Thus we can take $\gamma=2^{1/16}(\ee\Delta)^2$ and any $\xi$ strictly between $2^{1/32}(\ee\Delta)^2$ and $\gamma$.

With $\eta=2^{1/16}$ and $p_{\mathrm{time}}=1/[8(\ee\Delta)^7]$, we obtain
\begin{equation}\label{eq:time-threshold}
 \frac{27}{4}\mu^3\eta p_{\mathrm{time}}\gamma^2
 \le \frac{27}{32}\,2^{3/16}<1.
\end{equation}
Hence Lemma~\ref{lem:witness} and Lemma~\ref{lem:hit}\,(b) apply throughout $p\le p_{\mathrm{time}}$ with these constants $\gamma,\eta,C_0$. In particular, the factor $\eta>1$ used to bound large witnesses in Appendix~\ref{sec:proof-tail} is available even at $p=p_{\mathrm{time}}$.

\begin{proof}[Proof of the sequential bounds in Theorem~\ref{thm:main}]
Exactness and termination of the sequential decoder of
Appendix~\ref{sec:seq-alg} follow from Lemmas~\ref{lem:cert}
and~\ref{lem:jump}.

\paragraph{Linear classical memory.}
Re-zeroing an $O(n)$-length scratch array before every local search would cost $\Omega(n^2)$ time overall. To keep both total memory and initialization linear in $n$, we use sparse dirty-entry reset lists. At startup, allocate and initialize to zero in $O(n)$ time an array of
length $n$ storing the current candidate, together with a constant
number of temporary arrays: length-$n$ qubit arrays (membership marks
for $\mathcal H_q,\mathcal R_{q+1},\mathcal U_{q+1},\mathcal A_{q+1}$,
and BFS marks) and length-$m$ check arrays ($m\le d_{\mathrm v}n$, including partial-syndrome buffers). Alongside them, allocate matching lists of
capacities $n$ and $m$ that record each temporary entry on its first
modification during a local search, BFS, or scale update. Once a
temporary array is no longer needed, reset only its recorded entries to
zero. Each reset therefore takes time proportional to the number of
modified entries rather than $n$, and the total classical memory remains
$O(n)$ throughout, even up to $q=n+1$.

\paragraph{Cost of computing one label at scale $q$.}
Truncate a BFS from $i$ upon reaching $q$ vertices or exhausting the
component ($O(q)$ time and $O(q)$ additional memory). If the component
has $t<q$ vertices, recursively enumerate all assignments, at most
$4^t\le 4^{q-1}\le \gamma_{\mathrm{cmp}}^q$ in number, checking incident syndromes and tracking the
preferred minimum-weight feasible assignment
in $O(q)$ time per assignment and $O(q)$ additional memory.
Otherwise, execute the at most three singleton comparisons at $i$ by
depth-first search of $\mathsf{Compare}_q(U,c^{(1)},c^{(2)})$ of depth at most $h_q\le q$.
When extending $U$ by a qubit $j$ with label pair $(u,v)$,
mark $j\in U$ and update the two partial syndromes (stored in two of the $O(m)$ temporary check arrays) on the at most $d_{\mathrm v}$
incident checks in $O(1)$ time, undoing these updates upon backtracking.
To implement Step~2, note that every check with $(Hc^{(1)})_a\ne(Hc^{(2)})_a$ must
meet $U$. Scanning the at most $d_{\mathrm v}|U|\le d_{\mathrm v}q$ incident checks locates the
smallest-index differing check $a$ (or verifies $Hc^{(1)}=Hc^{(2)}$) in $O(q)$ time.
In Step~3, $|S_a\setminus U|\le d_{\mathrm c}-1$, and for each $j\in S_a\setminus U$
the nonzero linear functional $h_{aj}\colon\F^2\to\F$ splits $\F^2$ into
two equal-sized parity classes, giving at most $2\cdot 2+2\cdot 2=8$
opposite-parity pairs $(u,v)$ ($2$ for $h_{aj}\colon\F\to\F$ in the binary case), hence
at most $8(d_{\mathrm c}-1)=\gamma_{\mathrm{cmp}}$ recursive children. Each recursion level stores $O(1)$
local variables, and Step~4 tests check compatibility in $O(d_{\mathrm c})=O(1)$
time. Thus computing $\widehat c_i^{(q)}$ takes $O(q \gamma_{\mathrm{cmp}}^q)$ time and $O(q)$
additional memory.

\paragraph{Cost of testing from one root at scale $q$.}
Test~(i) inspects the at most $d_{\mathrm v}$ checks incident to root $i$ in $O(1)$
time. For tests~(ii) and~(iii), recall from Lemma~\ref{lem:tail} that every connected $t$-set containing $i$ is realized by its canonical BFS bitstring of length $(\Delta-1)t+1$ with $t-1$ ones. We therefore iterate $t$ from $1$ to
$\min\{2q-1,n\}$ and traverse all binary strings of length $(\Delta-1)t+1$
with $t-1$ ones by depth-first search, branching only along prefixes
that can still reach $t-1$ ones in the remaining positions. Because
every visited prefix extends to at least one complete string, each level
has at most $\binom{(\Delta-1)t+1}{t-1}\le 2\mu^t$ prefixes
(Lemma~\ref{lem:tail}), so the traversal visits $O(t\mu^t)$ nodes in
$O(t)$ additional memory. Each completed string is decoded in $O(t)$ time by BFS
(resetting the $O(t)$ visited entries afterward), discarding invalid
descriptions (re-testing a set $U$ via multiple valid bitstrings does not affect correctness). For $q\le t\le 2q-1$, count $|\widehat c^{(q)}|_U$ in $O(t)$ time
(test~(ii)). For $1\le t<q$, run an inner depth-first search over all
labelings $z$ with $\supp(z)=U$ (at most $3^t$, or $1$ in the binary case), checking whether $Hz=0$ and
whether $\widehat c^{(q)}$ is preferred to $\widehat c^{(q)}+z$ in $O(t)$ time (test~(iii)). Whenever a test fails with
support $U$, test $U\cap\mathcal H_q=\varnothing$ and, if disjoint, add
$U$ to $\mathcal H_q$ in $O(|U|)=O(q)$ time. Total testing time per root
is
\begin{equation}
 \poly(q)\left(1+\sum_{t=1}^{2q-1}\mu^t+\sum_{t=1}^{q-1}(3\mu)^t\right)
 \le\poly(q)\gamma_{\mathrm{test}}^q .
\end{equation}

\paragraph{Pointwise and expected running time.}
Initialization, scale $q=1$ ($\mathcal R_1=\mathcal A_1=V$, constant
time per qubit), and writing the final correction take $O(n)$ time.
For each $q\in\{1,\ldots,n\}$, scale $q+1$ is executed only when
$\mathcal H_q\ne\varnothing$ (hence $\mathcal W_q\ne\varnothing$). By
Lemma~\ref{lem:hit}\,(c), the multi-source BFS of radius $q+d_{\mathrm c}-1$ from
$\mathcal H_q$ takes $O(|\mathcal R_{q+1}|)$ time, recomputing labels on
$\mathcal R_{q+1}$ takes $O((q+1)\gamma_{\mathrm{cmp}}^{q+1}|\mathcal R_{q+1}|)$ time, and
testing from $\mathcal A_{q+1}$ takes $\poly(q)\gamma_{\mathrm{test}}^{q+1}|\mathcal A_{q+1}|$
time. Substituting~\eqref{eq:active-bounds} bounds the scale-$(q+1)$ work by $\poly(q)\bigl[(\gamma_{\mathrm{cmp}}\Delta_{\mathrm{br}})^q+\gamma_{\mathrm{test}}^q\bigr]|\mathcal W_q|$. Because the strict gap
$\max\{\gamma_{\mathrm{cmp}}\Delta_{\mathrm{br}},\gamma_{\mathrm{test}}\}<\xi$ in~\eqref{eq:growth} absorbs all polynomial factors in $q$, there exist constants $C_1,C_2>0$ such that for every valid syndrome,
\begin{equation}\label{eq:serial-point}
 T_{\mathrm{seq}}\le C_1 n+C_2\sum_{q=1}^{n}\xi^q|\mathcal W_q| .
\end{equation}
Taking expectations for $p\le p_{\mathrm{time}}$ and applying~\eqref{eq:tail} yields
\begin{equation}
 \E T_{\mathrm{seq}}\le C_1 n+C_2 C_0 n\sum_{q=1}^{n}(\xi/\gamma)^q=O(n),
\end{equation}
since $\xi<\gamma$. Worst-case classical memory is $O(n)$.
\end{proof}

\subsection{Parallel running time and polynomial memory}\label{sec:end}
We now analyze the parallel decoder of Appendix~\ref{sec:par-alg}. Lemma~\ref{lem:par-scale} shows that any single logarithmic scale $q=O(\log n)$ can be evaluated and tested in $O(\log n)$ parallel steps and $n^{O(1)}$ memory; we then specialize to $q_\ast=\min\{n+1,64\lceil\log_2 n\rceil\}$ and show that the rare sequential fallback contributes only $O(1)$ expected time.

\begin{lemma}\label{lem:par-scale}
For any integer scale $1\le q\le n+1$ with $q=O(\log n)$, computing
$\widehat c^{(q)}$ at all $n$ qubits, running all scale-$q$ local tests from all $n$
roots, and computing the global OR of all failure flags take
$O(\log n)$ parallel steps and $n^{O(1)}$ classical memory.
\end{lemma}
\begin{proof}
All tables and working arrays below have total size $n^{O(1)}$ and are
initialized to zero in parallel in $O(\log n)$ steps.

\paragraph{Small components.}
For each qubit $i\in V$ in parallel, run BFS from $i$ truncated at $q$
vertices in $O(q)$ steps. If the component has $t<q$ vertices,
sort its qubit indices in $O(\log q)$ parallel steps by rank-sorting (computing each qubit's rank via $t^2$ pairwise comparisons and binary-tree sums). Enumerate all assignments in $(\F^2)^t$
(or $\F^t$ in the binary case) in parallel by branching on one qubit
per step. This takes $O(q)$ steps and generates at most $4^t<4^q=n^{O(1)}$
assignments. Index them by $j$ in base~$4$ (base~$2$ for binary codes), with digits $0,1,2,3$ representing $I,X,Z,Y$ and larger qubit indices corresponding
to more significant digits, so among assignments of equal weight, the one with smaller $j$ is preferred under the order defined in Appendix~\ref{sec:tests}. For each assignment $j$, compute its weight
$w_j$ and check whether it matches the syndrome on the at most $d_{\mathrm v}t$
incident checks. These computations take $O(q)$ steps in parallel.
A parallel binary-tree reduction then selects the feasible assignment
with the lexicographically smallest pair $(w_j,j)$ in $O(q)$ steps.
Its label at qubit $i$ gives $\widehat c_i^{(q)}$.

\paragraph{Large components via bottom-up dynamic programming.}
Because $\mathsf{Compare}_q(U,c^{(1)},c^{(2)})$ depends only on the triple
$(U,c^{(1)},c^{(2)})$ and not on how $U$ was built, we evaluate all
reachable calls at scale $q$ in two phases using a dynamic-programming
table. To look up child subproblems $(U\cup\{j\},\ldots)$ statically in Phase~2, each connected set $U\ni i$ needs a unique canonical table address and vertex ordering, which we obtain from the canonical BFS encoding of Lemma~\ref{lem:tail}.
Allocate one table entry for every tuple
$(i,t,b_{\mathrm{BFS}},c^{(1)},c^{(2)})$, where $i\in V$ lies in a component of size at least $q$, $1\le t\le h_q$, $b_{\mathrm{BFS}}\in\{0,1\}^{(\Delta-1)t+1}$, and $(c^{(1)},c^{(2)})\in(\F^2)^t\times(\F^2)^t$ (or $\F^t\times\F^t$ in the binary case) stores the label pairs ordered by the BFS discovery order of $b_{\mathrm{BFS}}$. Give each entry an $O(n)$ working space
(for set membership, labels on $U$, and partial syndromes). The total
number of table entries is at most $n h_q\,2^{(\Delta-1)q+1}\,16^q=n^{O(1)}$,
so total memory is $n^{O(1)}$.

In \emph{Phase~1} ($O(q)$ parallel steps), all entries run in parallel:
\begin{enumerate}
 \item Discard the entry unless $c^{(1)}_j\ne c^{(2)}_j,\ \forall j\in[t]$. Decode $b_{\mathrm{BFS}}$ from root $i$ using its working space
 ($O(q)$ steps), discarding invalid strings that refer to a nonexistent
 neighbor, repeat a vertex, or fail to discover exactly $t$ vertices.
 \item Re-run canonical BFS from $i$ restricted to the decoded set $U$
 in $O(\Delta t)=O(q)$ steps to produce its canonical encoding
 $b_{\mathrm{BFS}}(U)$, clearing the $O(q)$ visited marks afterward. Discard the
 entry if $b_{\mathrm{BFS}}\ne b_{\mathrm{BFS}}(U)$. Thus every valid tuple
 $(i,U,c^{(1)},c^{(2)})$ has a \emph{unique} active table entry.
 \item Compute $|c^{(1)}|_U,|c^{(2)}|_U$ and the partial
 syndromes $Hc^{(1)},Hc^{(2)}$ in $O(d_{\mathrm v}t)=O(q)$ steps, and scan all at
 most $d_{\mathrm v}t$ incident checks to find the smallest-index check $a$ with
 $(Hc^{(1)})_a\ne(Hc^{(2)})_a$. If either side exceeds $\nu_q$, or if
 $Hc^{(1)}=Hc^{(2)}$, or if $S_a\setminus U=\varnothing$, record the
 outcome directly in $O(q)$ steps.
 \item Otherwise, iterate over each $j\in S_a\setminus U$ and each
 opposite-parity pair $(u,v)\in\F^2\times\F^2$ (or $\F\times\F$ in the binary case)
 with $h_{aj}(u)\ne h_{aj}(v)$ (at most $\gamma_{\mathrm{cmp}}=8(d_{\mathrm c}-1)$ children). For each child, temporarily add $j$ to $U$ and run canonical BFS from $i$ on $U\cup\{j\}$ to obtain its canonical bitstring ${b_{\mathrm{BFS}}}'$ and vertex ordering. Permute the extended labels into $(\tilde c^{(1)},\tilde c^{(2)})$ under that ordering, store the pointer to child entry $(i,t+1,{b_{\mathrm{BFS}}}',\tilde c^{(1)},\tilde c^{(2)})$, and clear the $O(q)$ visited marks ($O(q)$ steps per child, $O(\gamma_{\mathrm{cmp}}q)=O(q)$ steps total).
\end{enumerate}

In \emph{Phase~2} ($O(q)$ parallel steps), process the levels in decreasing
order from $t=h_q$ to $t=1$. At level $t$, each active non-leaf entry of size
$t$ uses the outcomes of its at most $\gamma_{\mathrm{cmp}}$ children at level $t+1$
to check compatibility and compute its own outcome in $O(1)$ steps. After
level $t=1$, each large-component root $i$ reads the at most three $t=1$
entries (with canonical string $0^\Delta$) in $O(1)$ steps to obtain
$\widehat c_i^{(q)}$.

\paragraph{Scale-$q$ local tests and global OR.}
From each root $i\in V$ in parallel, test~(i) checks the at most $d_{\mathrm v}$
incident checks of $i$ in $O(1)$ steps. For each size
$1\le t\le\min\{2q-1,n\}$, generate in parallel (branching one bit per
step in $O(q)$ steps) all bitstrings $b_{\mathrm{BFS}}\in\{0,1\}^{(\Delta-1)t+1}$
with $t-1$ ones. Each bitstring is decoded in $O(q)$ steps using its own
$O(n)$ working array (total memory
$n\cdot 2q\cdot 2^{(\Delta-1)(2q-1)+1}\cdot O(n)=n^{O(1)}$). For
$q\le t\le 2q-1$, test~(ii) counts $|\widehat c^{(q)}|_U$ in $O(q)$ steps. For
$1\le t<q$, generate in parallel (in $O(q)$ steps) all
labelings $z$ with $\supp(z)=U$ for each valid decoded $U$ (at most $3^t$).
For each $(i,t,b_{\mathrm{BFS}},z)$, test whether $Hz=0$ and whether $\widehat c^{(q)}$ is preferred to
$\widehat c^{(q)}+z$ in $O(q)$ steps using its own $O(n)$ working array (total memory
$n\cdot q\cdot 2^{(\Delta-1)q+1}\cdot 3^q\cdot O(n)=n^{O(1)}$). Finally,
combine all failure flags by a parallel binary-tree OR in $O(\log n)$
steps.
\end{proof}

\begin{proof}[Proof of the parallel bounds in Theorem~\ref{thm:main}]
Apply Lemma~\ref{lem:par-scale} at
$q_\ast=\min\{n+1,64\lceil\log_2 n\rceil\}=O(\log n)$. Computing $\widehat c^{(q_\ast)}$,
testing all scale-$q_\ast$ certificates, and evaluating the global OR take
$O(\log n)$ parallel steps and $n^{O(1)}$ classical memory. If the
global OR is zero, Lemma~\ref{lem:cert} certifies $\widehat c^{(q_\ast)}=c_{\min}(\sigma)$ and the
decoder outputs $\widehat c^{(q_\ast)}$ in $O(\log n)$ steps.

If the global OR is one, then necessarily $q_\ast=64\lceil\log_2 n\rceil\le n$
(since scale $n+1$ always passes). The sequential continuation
runs full-block scales $q+1=q_\ast+1,\ldots,n+1$ in order using the
$O(n)$-memory depth-first searches of Appendix~\ref{sec:space}, stopping
at the first passing scale. For each $q\in\{q_\ast,\ldots,n\}$, let
$T^{\mathrm{full}}_{q+1}$ be the number of sequential operations spent at scale
$q+1$ (including output on success), defined as $0$ if the decoder
already stopped at or before scale $q$. Reaching scale $q+1$ requires
some scale-$q$ test to fail, i.e., $\mathcal W_q\ne\varnothing$
(Lemma~\ref{lem:hit}\,(b)). Since $q\ge 64\lceil\log_2 n\rceil$, we have
$2^{q/32}\ge n^2$. Because $\xi>2^{1/32}\max\{\gamma_{\mathrm{cmp}},\gamma_{\mathrm{test}}\}$ by
\eqref{eq:growth}, the strict gap absorbs all polynomial factors in $q$
(giving $\poly(q)\max\{\gamma_{\mathrm{cmp}},\gamma_{\mathrm{test}}\}^{q+1}\le C_3 2^{-q/32}\xi^q\le (C_3/n^2)\xi^q$ for a constant $C_3>0$); using $\ind_{\{\mathcal W_q\ne\varnothing\}}\le|\mathcal W_q|$ yields
\begin{equation}\label{eq:full}
 T^{\mathrm{full}}_{q+1}
 \le n\poly(q)\max\{\gamma_{\mathrm{cmp}},\gamma_{\mathrm{test}}\}^{q+1}\ind_{\{\mathcal W_q\ne\varnothing\}}
 \le \frac{C_3}{n}\xi^q|\mathcal W_q| .
\end{equation}
Taking unconditional expectations via~\eqref{eq:tail} and summing over
$q=q_\ast,\ldots,n$ bounds the expected fallback time $\E T_{\mathrm{fb}}$ by
\begin{equation}\label{eq:fallback}
 \E T_{\mathrm{fb}}\le C_3 C_0\sum_{q=q_\ast}^{n}(\xi/\gamma)^q=O(1).
\end{equation}
Adding~\eqref{eq:fallback} to the $O(\log n)$ parallel steps through
scale $q_\ast$ yields $\E T_{\mathrm{par}}=O(\log n)$, and the worst-case classical memory
remains $n^{O(1)}$.
\end{proof}

We conclude with two remarks on Theorem~\ref{thm:main}. All time bounds above hold uniformly over block lengths, Tanner graphs with degree
bounds $d_{\mathrm c},d_{\mathrm v}$, and noise laws satisfying~\eqref{eq:app-noise}. The decoder
uses only the check matrix $H$ (the Tanner graph with its check Pauli
labels), the syndrome, and $d_{\mathrm c},d_{\mathrm v}$; it needs no
estimate of $p$ or $d$ and never uses $e$ or the logical Pauli generators. Our analysis assumes
perfect syndrome measurements; a circuit-level application requires a
compatible bounded-degree fault model justifying~\eqref{eq:app-noise}.

\proofappendix{Decoding time lower bounds}{Theorem~\ref*{thm:lower}}\label{sec:lower}
Consider an $[[n,k,d]]$ qLDPC code with $d\ge 2$. Let $c(\sigma)$ denote the output of a deterministic decoder. We require only that $Hc(\sigma)=\sigma$ for every $\sigma\in\im H$.
We allow arbitrary preprocessing of the code that is independent of the syndrome $\sigma$. In our computation model, each elementary sequential operation reads $O(1)$ syndrome bits. In the parallel model (an exclusive-write synchronous parallel machine with an arbitrary number of processors), each parallel step splits into a constant number of stages: in each stage, every elementary operation consults at most $B=O(1)$ current variables---which determine whether and where it writes and what value it writes---and at most one operation updates any given variable in that stage. Appendix~\ref{sec:lower-seq} proves the sequential/total-work bound $\Omega(n)$ by syndrome injectivity (Lemma~\ref{lem:rank}); Appendix~\ref{sec:lower-par} proves the parallel depth bound $\Omega(\log(1+kd/n))$ via Boolean-cube isoperimetry and low-degree polynomials (Lemma~\ref{lem:parallel-lower}); Appendix~\ref{sec:lower-proof} combines them to obtain Theorem~\ref{thm:lower}.

\subsection{Sequential running time lower bound}\label{sec:lower-seq}

\begin{lemma}\label{lem:rank}
For any $[[n,k,d]]$ qLDPC code with $d\ge 2$, we have $\rank H=n-k\ge n/d_{\mathrm c}$. Moreover, on every valid syndrome, a deterministic decoder must read at
least $\rank H$ distinct syndrome bits. This requires
$\Omega(\rank H)=\Omega(n)$ operations in total, whether the decoder runs
sequentially or in parallel; in particular, $T_{\mathrm{seq}}=\Omega(n)$.
\end{lemma}
\begin{proof}
Let $\Lambda$ be the set of syndrome coordinates read by the decoder
on input $\sigma$. If some nonzero $\sigma'\in\im H$ vanishes on $\Lambda$,
the decoder sees the same bits on $\sigma$ and $\sigma+\sigma'$.
Since any preprocessing of the code is independent of the syndrome,
determinism implies that the two runs agree at every step. The decoder
would then return the same correction for two distinct valid syndromes,
which is impossible. Thus projection onto $\Lambda$ is injective on $\im H$,
forcing $|\Lambda|\ge\rank H$. Since each operation reads $O(1)$ syndrome
bits, the total number of operations is $\Omega(\rank H)$.

Since $d\ge 2$, every qubit belongs to at least one check. Otherwise a single-qubit Pauli on an uncovered qubit would be a weight-one logical operator. A basis chosen from the rows of $H$ must therefore cover every qubit. Each basis check acts on at most $d_{\mathrm c}$ qubits, so $\rank H=n-k\ge n/d_{\mathrm c}$, giving $\Omega(\rank H)=\Omega(n)$ operations and hence $T_{\mathrm{seq}}=\Omega(n)$.
\end{proof}

\subsection{Parallel running time lower bound}\label{sec:lower-par}

\begin{lemma}\label{lem:parallel-lower}
For an $[[n,k,d]]$ qLDPC code with $d\ge 2$, every deterministic decoder requires $\Omega(\log(1+kd/n))$ parallel steps on every valid syndrome.
\end{lemma}
\begin{proof}
The proof double-counts the total edge variation of the decoder's stopped output on the Boolean cube $\F^{2n}$ in three steps: (1)~partitioning errors that terminate by step $\tau$ into $4^k$ equal-sized logical cosets, we use edge-isoperimetry and code distance to lower-bound the total variation by $2k(d-1)|A_\tau|$; (2)~representing the stopped output as a real multilinear polynomial of degree at most $D_\tau$, the Fourier total-influence identity upper-bounds the same variation by $4D_\tau n|A_\tau|$, canceling $|A_\tau|$ and forcing $D_\tau\ge k(d-1)/(2n)$; (3)~tracking how fast multilinear degree can grow across exclusive-write parallel stages gives $D_\tau\le 4d_{\mathrm c}C_{\mathrm{deg}}^\tau$, yielding $\tau=\Omega(\log(1+kd/n))$.

First, we work on the Boolean cube of physical errors $e\in\F^{2n}$. Every vertex gives a valid syndrome $He$, even when the measured checks are redundant. Let $e^{(j)}$ denote $e$ with its $j$th bit flipped. Adjacent vertices differ by a single-qubit Pauli.

For an integer $\tau\ge 0$, consider the set
\begin{equation}\label{eq:lower-stopped}
 A_\tau=\{e\in\F^{2n}:T_{\mathrm{par}}(He)\le\tau\}.
\end{equation}
Suppose $A_\tau\ne\varnothing$. For each $e\in A_\tau$, the residual Pauli $P(e+c(He))$ commutes with every check. Write $L(e)\in\F^{2k}$ for its logical Pauli label modulo stabilizers and let $A_{\tau,\lambda}=\{e\in A_\tau:L(e)=\lambda\}$.

For any $\lambda,\lambda'\in\F^{2k}$, choose a representative $P(z)$ of the logical Pauli with label $\lambda+\lambda'$. Since $Hz=0$, adding $z$ leaves the syndrome, decoding time, and correction unchanged. The map $e\mapsto e+z$ is therefore a bijection from $A_{\tau,\lambda}$ to $A_{\tau,\lambda'}$. Hence each class has size $|A_\tau|/4^k$.

Let $\partial S$ consist of the cube edges with exactly one endpoint in $S$. By the edge-isoperimetric inequality~\cite{Harper1964,ODonnell2014},
\begin{equation}\label{eq:lower-boundary}
 \sum_{\lambda\in\F^{2k}}|\partial A_{\tau,\lambda}|
 \ge \sum_{\lambda\in\F^{2k}}|A_{\tau,\lambda}|
 \log_2\frac{2^{2n}}{|A_{\tau,\lambda}|}
 =|A_\tau|\log_2\frac{2^{2n}4^k}{|A_\tau|}
 \ge 2k|A_\tau|.
\end{equation}

To measure how much the output changes across these edges---while keeping the total squared norm proportional to $|A_\tau|$ (so $|A_\tau|$ cancels even when $A_\tau$ is tiny) and matching qubit weight via one-hot indicators---define the vector $F_\tau(e)$ with coordinates
\begin{equation}\label{eq:lower-output}
 F_{\tau,i,u}(e)=\ind_{\{e\in A_\tau\}}\ind_{\{c_i(He)=u\}},
 \qquad i\in[n],\quad u\in\F^2 .
\end{equation}
Thus $F_\tau(e)$ is zero until the decoder stops and then has one nonzero coordinate per qubit. Consider an edge from $e\in A_{\tau,\lambda}$ to $e'=e^{(j)}\notin A_{\tau,\lambda}$. If $e'\notin A_\tau$, then $\|F_\tau(e)-F_\tau(e')\|_2^2=n$. Otherwise the two residual Paulis differ by a nontrivial logical Pauli, so
\begin{equation}\label{eq:lower-distance}
 d\le |e+e'+c(He)+c(He')|\le 1+|c(He)+c(He')|.
\end{equation}
The corrections therefore differ on at least $d-1$ qubits, giving $\|F_\tau(e)-F_\tau(e')\|_2^2\ge 2(d-1)$. Here the weight counts qubits, so a change between any two distinct Pauli labels contributes exactly two to the squared norm.

Compare each undirected boundary edge's contribution to the directed sum $\sum_e\sum_j\|F_\tau(e)-F_\tau(e^{(j)})\|_2^2$ (where every undirected edge appears twice, once in each direction) against its count in~\eqref{eq:lower-boundary}. An undirected edge between two classes $A_{\tau,\lambda}$ and $A_{\tau,\lambda'}$ contributes at least $2\cdot 2(d-1)=4(d-1)$ to the directed sum and $2$ to~\eqref{eq:lower-boundary}; an undirected edge leaving $A_\tau$ contributes $2n\ge 2(d-1)$ to the directed sum and $1$ to~\eqref{eq:lower-boundary}. Since both ratios are at least $2(d-1)\ge d-1$, summing over directed edges gives
\begin{equation}\label{eq:lower-variation}
 \sum_{e\in\F^{2n}}\sum_{j=1}^{2n}\|F_\tau(e)-F_\tau(e^{(j)})\|_2^2
 \ge (d-1)\sum_{\lambda\in\F^{2k}}|\partial A_{\tau,\lambda}|
 \ge 2k(d-1)|A_\tau|.
\end{equation}

Second, we bound the same sum from above. Let $D_\tau$ be the largest degree of the real multilinear polynomials representing the coordinates of $F_\tau$ on $\F^{2n}$. For any real function $f$ on this cube with degree at most $D_\tau$, the Fourier formula for total influence~\cite[Theorem~2.38]{ODonnell2014} and Parseval's identity give
\begin{equation}\label{eq:lower-fourier}
 \sum_{e\in\F^{2n}}\sum_{j=1}^{2n}\bigl(f(e)-f(e^{(j)})\bigr)^2
 =4\cdot 2^{2n}\sum_{S\subseteq[2n]}|S|\widehat f(S)^2
 \le 4D_\tau\sum_{e\in\F^{2n}}f(e)^2 .
\end{equation}
Here $\widehat f(S)=2^{-2n}\sum_e f(e)(-1)^{\sum_{j\in S}e_j}$, which vanishes for $|S|>D_\tau$ because the affine substitution $e_j=(1-(-1)^{e_j})/2$ preserves multilinear degree, so each monomial involves at most $D_\tau$ bits. Since $\sum_e\|F_\tau(e)\|_2^2=n|A_\tau|$, summing~\eqref{eq:lower-fourier} over the coordinates of $F_\tau$ bounds the left-hand side of~\eqref{eq:lower-variation} by $4D_\tau n|A_\tau|$. As $A_\tau\ne\varnothing$, dividing by $4n|A_\tau|$ yields
\begin{equation}\label{eq:lower-degree}
 D_\tau\ge\frac{k(d-1)}{2n}.
\end{equation}

Third, it remains to bound how fast the degree can grow. For each intermediate variable $X_a$ and possible value $\alpha$, represent $\ind_{\{X_a=\alpha\}}$ by a real multilinear polynomial in the $2n$ bits of $e$. Include the termination bit and the output labels, which remain unchanged after termination, and assign unused variables a distinct inactive value. Each initial syndrome bit is the parity of at most $2d_{\mathrm c}$ bits of $e$, and all other initial values are independent of $e$. Hence the maximum initial degree is at most $2d_{\mathrm c}$.

As specified in the parallel model above, split a parallel step into a constant number of stages, in each of which an elementary operation consults $r\le B=O(1)$ current values determining whether and where it writes and the value it writes. If the current degree bound is $\ell$, the indicator of any sequence of $r$ observations $(u_1,\ldots,u_r)$ is a product $\prod_{i=1}^r\ind_{\{X_{a_i}=u_i\}}$ of degree at most $B\ell$. This holds for adaptive reads because $u_1,\ldots,u_{i-1}$ determine the address $a_i$.

Let $W_a$ be the event that $X_a$ is updated and $W_a(\alpha)$ the event that it is assigned $\alpha$. Since at most one operation updates $X_a$ in a stage, each event is a disjoint union of the corresponding observation sequences, so its indicator is the sum of their indicators (and summing polynomials does not increase degree). Both indicators thus have degree at most $B\ell$. The new value $X'_a$ satisfies
\begin{equation}\label{eq:lower-update}
 \ind_{\{X'_a=\alpha\}}=\ind_{\{X_a=\alpha\}}(1-\ind_{W_a})+\ind_{W_a(\alpha)} .
\end{equation}
Multilinearization does not increase degree, so the degree after one stage is at most $(B+1)\ell$. After $\tau$ parallel steps it is at most $2d_{\mathrm c}C_{\mathrm{deg}}^\tau$ for a constant $C_{\mathrm{deg}}>1$~(cf.~\cite{DietzfelbingerKutylowskiReischuk1994,NisanSzegedy1994}). Each coordinate in~\eqref{eq:lower-output} is the product of the termination bit and an indicator for a current output label, adding their degree bounds to at most $4d_{\mathrm c}C_{\mathrm{deg}}^\tau$. Thus
\begin{equation}\label{eq:lower-growth}
 \frac{kd}{4n}\le\frac{k(d-1)}{2n}\le D_\tau\le 4d_{\mathrm c}C_{\mathrm{deg}}^\tau .
\end{equation}
Since $\rank H\ge n/d_{\mathrm c}\ge 1$, Lemma~\ref{lem:rank} implies that reading the syndrome requires at least one step. Thus $\tau\ge 1$, and~\eqref{eq:lower-growth} gives
\begin{equation}\label{eq:lower-elapsed}
 \log(1+kd/n)\le \log(1+16d_{\mathrm c})+\tau\log C_{\mathrm{deg}}=O(\tau).
\end{equation}
For any valid syndrome $\sigma$, take $\tau=T_{\mathrm{par}}(\sigma)$. Every $e$ with $He=\sigma$ then belongs to $A_\tau$, so~\eqref{eq:lower-elapsed} applies to this $\sigma$.
\end{proof}

\subsection{Proof of Theorem~\ref{thm:lower}}\label{sec:lower-proof}
\begin{proof}
Lemmas~\ref{lem:rank} and~\ref{lem:parallel-lower} give~\eqref{eq:lower-general} for every valid syndrome. If $k=\Theta(n)$ and $d=\Omega(n^\alpha)$ for some constant $\alpha>0$, then $\log(1+kd/n)=\Omega(\log n)$. Averaging the two bounds over any noise distribution gives~\eqref{eq:lower}.
\end{proof}

\proofappendix{Runtime tail upper bounds}{Theorem~\ref*{thm:tradeoff}}\label{sec:proof-tail}
This appendix proves Theorem~\ref{thm:tradeoff} using the physical-error witness framework of Appendix~\ref{sec:dense} and the constants $\xi,\gamma,\eta,C_0,C_1,C_2$ chosen in Appendix~\ref{sec:space}. In Appendix~\ref{sec:time-scales}, the sequential tail bound faces a core obstacle: under local stochastic noise, overlapping witnesses are correlated, preventing naive high-moment bounds; we overcome this by splitting witnesses into large ($|F|>j_t$, handled by first-moment Markov) and small ($|F|\le j_t$, where bounded overlap lets us extract $\ell_t=\lceil\log t\rceil$ pairwise-disjoint witnesses whose local stochastic probability upper bounds factorize ($\Pr(\bigcup F_r\subseteq E)\le\prod p^{|F_r|}$)). In Appendix~\ref{sec:parallel-tail}, the parallel tail bound is simpler because exceeding $t\ge C\log n$ forces a sequential fallback driven by the single largest failing scale $M\ge q_t$.

\subsection{Sequential running time}\label{sec:time-scales}
\begin{proof}[Proof of the sequential bound in Theorem~\ref{thm:tradeoff}]
We show that there exist constants $C_{\mathrm{seq}},c>0$ depending only on the degree
bounds such that for $0<p\le p_{\mathrm{time}}$,
\begin{equation}\label{eq:runtime-tails}
 \Pr(T_{\mathrm{seq}}>t)\le \frac{C_{\mathrm{seq}} n}{t^{1+c\log(1/p)}},
 \qquad \forall\, t\ge C_{\mathrm{seq}} n.
\end{equation}
By Markov's inequality and Theorem~\ref{thm:main},
\begin{equation}\label{eq:exp-time}
 \Pr(T_{\mathrm{seq}}>t)\le \frac{\E T_{\mathrm{seq}}}{t}=O(n/t)\qquad(t>0).
\end{equation}
At $t=C_{\mathrm{seq}} n$, this gives only a constant upper bound. To gain the extra factor $t^{-c\log(1/p)}$ for all $t\ge C_{\mathrm{seq}}n$, we express $T_{\mathrm{seq}}$ as a linear sum $\Phi$ over physical-error witnesses and split $\Phi=\Phi_{\mathrm{large}}+\Phi_{\mathrm{small}}$ at witness size $j_t=\Theta(\log t)$. A single large witness ($|F|>j_t$) is already rare enough that first-moment Markov's inequality gives the $t^{-c\log(1/p)}$ factor immediately. For small witnesses ($|F|\le j_t$), local stochastic noise does not make overlapping indicators independent, so standard Chernoff or raw moment bounds fail; instead, we bound the total weight of small witnesses passing through any single qubit by $O(\sqrt t\log^2 t)=o(t)$, which guarantees that whenever $\Phi_{\mathrm{small}}>t/3$ we can greedily pick $\ell_t=\lceil\log t\rceil$ pairwise-disjoint small witnesses and bound the resulting disjoint-tuple moment $Z_t$, where the local stochastic upper bound~\eqref{eq:app-noise} factorizes cleanly.

\paragraph{From physical errors to decoding time.}
Recall from Appendices~\ref{sec:dense} and~\ref{sec:space} that $\mathfrak W_{i,q}$ is the sample-independent family of physical-error witnesses for $\{i\in\mathcal W_q\}$ (Eq.~\eqref{eq:witness-event}), and $T_{\mathrm{seq}}\le C_1 n+C_2\sum_{q=1}^n\xi^q|\mathcal W_q|$ (Eq.~\eqref{eq:serial-point}).
For each triple $\omega=(i,q,F)$ with $F\in\mathfrak W_{i,q}$, put
$u_\omega=C_2\xi^q$. Counting every witness can only increase the
bound, so~\eqref{eq:witness-event} and~\eqref{eq:serial-point} give
\begin{equation}\label{eq:witness-time}
 T_{\mathrm{seq}}\le C_1 n+\Phi,\qquad \Phi=\sum_\omega u_\omega\ind_{\{F\subseteq E\}}.
\end{equation}
Summing the witness bound~\eqref{eq:root-tail} at $p=p_{\mathrm{time}}$ (where $\eta=2^{1/16}>1$ and $\xi<\gamma$) over all qubits and
scales with these weights leaves a factor $\eta>1$ per error even at
$p=p_{\mathrm{time}}$:
\begin{equation}\label{eq:coeff}
 \sum_\omega u_\omega(\eta p_{\mathrm{time}})^{|F|}
 \le C_0 C_2 n\sum_{q\ge 1}(\xi/\gamma)^q=:C_4 n .
\end{equation}

To control overlaps when greedily peeling off disjoint small witnesses below, consider a qubit $i'$ and a witness size $j\ge 1$. Then
\begin{equation}\label{eq:through-site}
 \sum_{\omega:\,i'\in F,\,|F|=j} u_\omega\le \gamma_{\mathrm{ov}}^j
\end{equation}
for a constant $\gamma_{\mathrm{ov}}\ge 2$ depending only on $d_{\mathrm c},d_{\mathrm v},\xi$. Indeed, by
\eqref{eq:witness} each such $F$ lies in a connected set $J$ of at most
$3j$ qubits containing $i'$. There are at most $\sum_{h=1}^{3j}2\mu^h$
choices for $J$ (Lemma~\ref{lem:tail}), $2^{3j}$ for the subset $F\subseteq J$, $3j$ for
$i\in J$, and $2j$ for $q\le 2j$, and each weight satisfies
$u_\omega\le C_2\xi^{2j}$.

\paragraph{Large sets of errors.}
For $t\ge C_{\mathrm{seq}} n$, set $j_t=\lfloor\log t/(2\log\gamma_{\mathrm{ov}})\rfloor$ (chosen so that $\gamma_{\mathrm{ov}}^{j_t}\le\sqrt t$ in the overlap bound below).
Split $\Phi=\Phi_{\mathrm{large}}+\Phi_{\mathrm{small}}$ according to whether
$|F|>j_t$ or $|F|\le j_t$. By~\eqref{eq:app-noise}, each term in
$\E\Phi_{\mathrm{large}}$ is at most $(p/(\eta p_{\mathrm{time}}))^{j_t+1}$
times its counterpart in~\eqref{eq:coeff}. Since $0<p\le p_{\mathrm{time}}<1/\eta$,
we have $\log(\eta p_{\mathrm{time}}/p)/\log(1/p)\ge\log\eta/\log(1/p_{\mathrm{time}})$ (as the left-hand side increases with $\log(1/p)$).
Combining this with $j_t+1>\log t/(2\log\gamma_{\mathrm{ov}})$ gives
\begin{equation}\label{eq:tail-factor}
 \left(\frac{p}{\eta p_{\mathrm{time}}}\right)^{j_t+1}
 \le t^{-c\log(1/p)},\qquad
 c=\frac{\log\eta}{2\log\gamma_{\mathrm{ov}}\log(1/p_{\mathrm{time}})}>0.
\end{equation}
Markov's inequality now gives
\begin{equation}\label{eq:large}
 \Pr(\Phi_{\mathrm{large}}>t/3)\le\frac{3\E\Phi_{\mathrm{large}}}{t}
 \le\frac{3C_4 n}{t^{1+c\log(1/p)}}.
\end{equation}

\paragraph{Many small sets of errors.}
Let $\ell_t=\lceil\log t\rceil$. In the expansion of
$\Phi_{\mathrm{small}}^{\ell_t}$, let $Z_t$ be the sum of the terms for which
$F_1,\ldots,F_{\ell_t}$ are pairwise disjoint, namely
\begin{equation}\label{eq:disjoint-def}
 Z_t=\sum_{\substack{(\omega_1,\ldots,\omega_{\ell_t}):\ |F_r|\le j_t\\ F_1,\ldots,F_{\ell_t}\ \text{pairwise disjoint}}} \prod_{r=1}^{\ell_t} u_{\omega_r}\ind_{\{F_r\subseteq E\}}.
\end{equation}
To bound $Z_t$ from below
when $\Phi_{\mathrm{small}}>t/3$, we choose the witnesses one at a time.
After $r<\ell_t$ choices, their union $U_r$ contains at most $\ell_t j_t$
qubits. By~\eqref{eq:through-site}, the total weight of small witnesses
meeting $U_r$ is at most
\begin{equation}\label{eq:overlap}
 |U_r|\sum_{j=1}^{j_t}\gamma_{\mathrm{ov}}^j
 \le \ell_t j_t\sum_{j=1}^{j_t}\gamma_{\mathrm{ov}}^j
 =O(\sqrt{t}\log^2 t)=o(t).
\end{equation}
Choose $C_{\mathrm{seq}}\ge\max\{3C_1,6\ee(C_4+1)\}$ large enough that
\eqref{eq:overlap} is at most $t/6$ for all $t\ge C_{\mathrm{seq}} n$.
At each step, the remaining triples with $F\subseteq E$ and
$F\cap U_r=\varnothing$ then have total weight at least $t/6$.
Summing over all ordered choices gives $Z_t\ge(t/6)^{\ell_t}$.

For disjoint witnesses, the noise bound~\eqref{eq:app-noise} gives
$\Pr(\bigcup_{r=1}^{\ell_t}F_r\subseteq E)\le\prod_{r=1}^{\ell_t}p^{|F_r|}$.
Since each witness contains at least one qubit and $p/(\eta p_{\mathrm{time}})<1$, \eqref{eq:coeff} yields
\begin{equation}\label{eq:disjoint-moment}
 \E Z_t\le \left(\sum_\omega u_\omega p^{|F|}\right)^{\ell_t}
 \le \left(C_4 n\frac{p}{\eta p_{\mathrm{time}}}\right)^{\ell_t}.
\end{equation}
Since $6C_4 n/t\le\ee^{-1}$ and $\ell_t\ge j_t+1$ (as $\gamma_{\mathrm{ov}}\ge 2$ gives $2\log\gamma_{\mathrm{ov}}\ge 2\log 2>1$), Markov's inequality
and~\eqref{eq:tail-factor} give
\begin{equation}\label{eq:small}
 \Pr(\Phi_{\mathrm{small}}>t/3)
 \le \frac{\E Z_t}{(t/6)^{\ell_t}}
 \le \left(\frac{6C_4 n}{t}\right)^{\ell_t}
     \left(\frac{p}{\eta p_{\mathrm{time}}}\right)^{\ell_t}
 \le t^{-1-c\log(1/p)}.
\end{equation}

Since $C_1 n\le t/3$, the bound~\eqref{eq:witness-time} implies that
$T_{\mathrm{seq}}>t$ requires $\Phi_{\mathrm{large}}>t/3$ or $\Phi_{\mathrm{small}}>t/3$.
Combining~\eqref{eq:large} and~\eqref{eq:small} gives
$\Pr(T_{\mathrm{seq}}>t)\le (3C_4 n+1)/t^{1+c\log(1/p)}\le C_{\mathrm{seq}} n/t^{1+c\log(1/p)}$.

This proves the sequential bound in Eq.~\eqref{eq:tradeoff} with $C=C_{\mathrm{seq}}$.
\end{proof}

\subsection{Parallel running time}\label{sec:parallel-tail}
\begin{proof}[Proof of the parallel bound in Theorem~\ref{thm:tradeoff}]
Unlike the sequential case, exceeding a budget $t\ge C\log n$ in parallel forces a sequential fallback, whose cost is controlled by the single largest scale $M$ at which $\mathcal W_M\ne\varnothing$. We show that $T_{\mathrm{par}}>t$ forces $M\ge q_t=\Omega(\log[n(n+t)])$, and then bound $\Pr(\mathcal W_{q_t}\ne\varnothing)$ directly.
Let
\begin{equation}\label{eq:parallel-tail-parameters}
 M=\max\bigl(\{0\}\cup\{q:\mathcal W_q\ne\varnothing\}\bigr),\qquad
 \gamma_{\max}=\max\{\gamma_{\mathrm{cmp}},\gamma_{\mathrm{test}}\}.
\end{equation}
We may assume $q_\ast\le n$, since scale $n+1$ always passes.
For $t\ge C\log n$ with $C$ sufficiently large, $T_{\mathrm{par}}>t$
requires a sequential fallback, so $M\ge q_\ast=64\lceil\log_2 n\rceil$.
By Lemma~\ref{lem:hit}\,(b), the last scale reached is $M+1$.
Summing the first bound in~\eqref{eq:full} over $q=q_\ast,\ldots,M$ gives $n+T_{\mathrm{par}}\le n\poly(M)\gamma_{\max}^M$; multiplying by $n$ (which we can afford because $n^2\le 2^{M/32}$) yields
\begin{equation}\label{eq:parallel-tail-time}
 n(n+t)\le n(n+T_{\mathrm{par}})
 \le n^2\poly(M)\gamma_{\max}^M\le \xi^M.
\end{equation}
The last inequality holds for all sufficiently large $M$ by~\eqref{eq:growth} ($2^{1/32}\gamma_{\max}<\xi$).
Because $M\ge 64\lceil\log_2 n\rceil$ on fallback implies $n\le 2^{M/64}$, the fallback time $T_{\mathrm{par}}$ is bounded by a function of $M$ alone; increasing $C$ (so $t\ge C\log n\ge C\log 2$ is large) therefore excludes the remaining finitely many values of $M$.

Thus $T_{\mathrm{par}}>t$ implies $M\ge q_t$, where
$q_t=\max\{q_\ast,\lceil\log_\xi[n(n+t)]\rceil\}$.
Every witness $F\in\mathfrak W_{i,q_t}$ at scale $q_t$ contains at least $q_t/2$ physical errors
by~\eqref{eq:witness}, so $p^{|F|}=(\eta p_{\mathrm{time}})^{|F|}(p/(\eta p_{\mathrm{time}}))^{|F|}\le(\eta p_{\mathrm{time}})^{|F|}(p/(\eta p_{\mathrm{time}}))^{q_t/2}$. Applying~\eqref{eq:root-tail} at $p_{\mathrm{time}}$
and using~\eqref{eq:event} together with $\eta^{q_t/2}=2^{q_t/32}\ge n^2$ (as $\eta=2^{1/16}$ and $q_t\ge q_\ast\ge 64\log_2 n$), we obtain
\begin{equation}\label{eq:parallel-tail-probability}
 \begin{aligned}
  \Pr(T_{\mathrm{par}}>t)
  &\le \Pr(\mathcal W_{q_t}\ne\varnothing)\\
  &\le \frac{C_0 n}{q_t}\gamma^{-q_t}
       \left(\frac{p}{\eta p_{\mathrm{time}}}\right)^{q_t/2}\\
  &\le \frac{C_0}{nq_t}
       \left(\gamma\sqrt{\frac{p_{\mathrm{time}}}{p}}\right)^{-q_t}.
 \end{aligned}
\end{equation}
Since $\gamma>\xi>1$, decreasing $c>0$ if necessary gives
$\gamma\sqrt{p_{\mathrm{time}}/p}\ge\xi^{1+c\log(1/p)}$
at $p=p_{\mathrm{time}}$. Taking $c\log\xi\le 1/2$ ensures that this
inequality holds for all $0<p\le p_{\mathrm{time}}$ (comparing slopes in $\log(1/p)$).
The parallel bound follows from $\xi^{q_t}\ge n(n+t)$ and
$q_t=\Omega(\log(n+t))$, after increasing $C$ if necessary.
\end{proof}

\proofappendix{Runtime tail lower bounds}{Theorem~\ref*{thm:tradeoff-lower}}\label{sec:proof-tail-lower}
This appendix proves Theorem~\ref{thm:tradeoff-lower} by reducing parameterized \textsc{Clique} to minimum-weight decoding on an asymptotically good CSS qLDPC code family. Recall that the assumption $\textsc{Clique}\notin\mathsf{FPT}_{\mathrm{uni}}$~\cite{ChenEickmeyerFlum2012} rules out any single deterministic algorithm that decides whether an $N$-vertex graph contains an $r$-clique in time $f(r)N^c$ with $c$ independent of $r$, where $\mathsf{FPT}_{\mathrm{uni}}$ allows arbitrary (not necessarily computable) $f$, whereas $\mathsf{FPT}$ requires $f$ to be computable.

The reduction proceeds in four modular steps. First, Lemma~\ref{lem:clique-gadget} encodes $r$-clique on an $N$-vertex graph into a bounded-degree linear system $Ax=\sigma_\star$ and thickens it into a zero-logical-qubit CSS qLDPC gadget $\mathcal C_{\mathrm{gad}}$ with a planted $X$ error $P_{\mathrm{gad}}$ of weight $L=O(r^2\log N)$ whose minimum $X$-correction weight is $L-1$ if an $r$-clique exists and $L$ otherwise. Second, to obtain linear rate and linear distance without creating a trivial disconnected code $\mathcal C_{\mathrm{data}}\otimes\mathcal C_{\mathrm{gad}}$, Lemma~\ref{lem:data-code} constructs a polynomial-time asymptotically good CSS data code $\mathcal C_{\mathrm{data}}$ of length $n_0=\Theta(M_{\mathrm{gad}}^2)$ that has no nontrivial tensor decomposition and whose $Z$-check matrix has distinct nonzero columns (ruling out cheap local weight-$1$ or weight-$2$ $X$-changes on $\mathcal C_{\mathrm{data}}$). Third, Lemma~\ref{lem:coupled-code} couples $\mathcal C_{\mathrm{data}}$ and $\mathcal C_{\mathrm{gad}}$ via a depth-three CNOT circuit $U$ to produce an indecomposable asymptotically good CSS qLDPC code $\mathcal C$ and a planted weight-$3L$ $X$ error $P_\star$ that anticommutes with a logical operator $\overline Z$ and preserves the one-unit minimum-weight gap ($3L-1$ vs.\ $3L$). Finally, the proof of Theorem~\ref{thm:tradeoff-lower} simulates the sequential and parallel decoders in alternating steps to extract a single hard code family and places independent $X$ noise of strength $p$ on $\supp(P_\star)$.

\begin{lemma}\label{lem:clique-gadget}
Given an $N$-vertex simple graph and an integer $2\le r\le N$, set $h=\lceil\log_2 N\rceil\ge 1$, $K=r(r-1)(2h+1)$, and $L=K+1$ (which is odd). One can construct in $\poly(N)$ time a binary CSS qLDPC code $\mathcal C_{\mathrm{gad}}$ on $M_{\mathrm{gad}}$ qubits with check weights and qubit degrees at most $6$, zero logical qubits, check matrices $H_Z,H_X$ having no zero columns, and a planted $X$ error $P_{\mathrm{gad}}$ of weight $L$ such that:
\begin{enumerate}[(a)]
 \item $N<M_{\mathrm{gad}}=O(N^6\log N)$ (with exponent independent of $r$); and
 \item the minimum weight of an $X$ correction on $\mathcal C_{\mathrm{gad}}$ matching the syndrome of $P_{\mathrm{gad}}$ is $K=L-1$ if the graph contains an $r$-clique and $L$ otherwise.
\end{enumerate}
\end{lemma}
\begin{proof}
We first construct a bounded-degree linear system $Ax=\sigma_\star$ whose minimum-weight solutions encode $r$-cliques, and then thicken $A$ into the CSS gadget $\mathcal C_{\mathrm{gad}}$.

\paragraph{Encoding a clique into a sparse linear system.}
Label the $N$ vertices by distinct $h$-bit strings in $\{0,1\}^h$.
To choose one vertex for each of the $r$ clique slots and check adjacency for every ordered pair of distinct slots $i\ne j$ in $[r]$, take a complete binary tree
$T_{ij}$ of depth $2h$ with one bit per node. Index each depth-$d$ node by its $d$-bit root-to-node path: depth-$h$ nodes correspond to candidate vertex labels $u\in\{0,1\}^h$ for slot $i$, and depth-$2h$ leaves $uv\in\{0,1\}^{2h}$ correspond to ordered pairs $(u,v)$ for slots $(i,j)$. Impose four groups of linear constraints over $\F$:
\begin{itemize}
 \item \emph{Tree parity:} each internal node equals the XOR of its two children.
 \item \emph{Roots:} link all $r(r-1)$ roots by a chain of pairwise equalities and set the first root to $1$.
 \item \emph{Depth-$h$ consistency:} for each $i\in[r]$ and each $u\in\{0,1\}^h$, link the depth-$h$ node $u$ across all $T_{ij}$ ($j\ne i$) by a chain of pairwise equalities.
 \item \emph{Leaf symmetry and adjacency:} for each $i<j$ and $u,v\in\{0,1\}^h$, equate leaf $uv$ of $T_{ij}$ with leaf $vu$ of $T_{ji}$, and add weight-one zero constraints setting both leaves to $0$ unless $u,v$ label adjacent vertices (note that $u=v$ is non-adjacent since the graph is simple).
\end{itemize}
Write this system as $Ax=\sigma_\star$ with $A\in\F^{N_{\mathrm{eq}}\times N_{\mathrm{var}}}$. It has $|\sigma_\star|=1$ (the single root-$1$ constraint) and row weight at most $3$ (with no zero row). Because $h\ge 1$, depths $0,h,2h$ are distinct; each variable appears in at most $2$ tree equations and at most $2$ other constraints, so the column weight is at most $4$ (and at least $1$, since every node lies in a tree equation).
Counting nodes across the $r(r-1)$ trees gives $N_{\mathrm{var}}=r(r-1)(2^{2h+1}-1)$, so $4N^2\le N_{\mathrm{var}}\le 8N^4$ (using $2\le r\le N$ and $N\le 2^h<2N$), and $N_{\mathrm{eq}}\le 4N_{\mathrm{var}}$.

Because every root equals $1$ and each parent is the XOR of its children, induction down the tree forces the parity of all variables at each of the $2h+1$ levels of each tree $T_{ij}$ to be $1$ (odd), so every level contains at least one $1$ and hence
$|x|\ge K=r(r-1)(2h+1)$. Equality holds if and only if each level of each $T_{ij}$ has a unique $1$ (forcing the $1$s to form a single root-to-leaf path $u_{ij}v_{ij}$), with consistent vertex labels $u_{ij}=u_i$ at depth $h$, swapped labels $v_{ij}=u_j$ across $T_{ij}$ and $T_{ji}$, and adjacent pairs $(u_i,u_j)$ at the leaves---exactly encoding an $r$-clique. Since $r(r-1)$ is even, $K$ is even and $L=K+1$ is odd.

\paragraph{Encoding the syndrome into a CSS gadget.}
Let $D$ be the $L\times L$ unit lower bidiagonal matrix, acting by $(Dy)_1=y_1$ and $(Dy)_s=y_s+y_{s-1}$ for $2\le s\le L$. Define the CSS code $\mathcal C_{\mathrm{gad}}$
on $M_{\mathrm{gad}}=L(N_{\mathrm{var}}+N_{\mathrm{eq}})$ qubits with check matrices
\[
 H_Z=[I_L\otimes A\quad D\otimes I_{N_{\mathrm{eq}}}],\qquad
 H_X=[D^\top\otimes I_{N_{\mathrm{var}}}\quad I_L\otimes A^\top].
\]
Since $L=O(r^2\log N)=O(N^2\log N)$ and $4N^2\le N_{\mathrm{var}}+N_{\mathrm{eq}}=O(N^4)$, we have $N<M_{\mathrm{gad}}=O(N^6\log N)$, giving~(a).
The checks commute since $H_ZH_X^\top=D\otimes A+D\otimes A=0$ over $\F$.
The row weights of $H_Z$ and $H_X$ are at most $3+2=5$ and $2+4=6$,
respectively, and counting both check types, the qubit degrees in the
two column blocks are at most $4+2=6$ and $2+3=5$, respectively.
Because $D\otimes I_{N_{\mathrm{eq}}}$ and $D^\top\otimes I_{N_{\mathrm{var}}}$ are invertible and $A$ has no zero row or zero column, neither $H_Z$ nor $H_X$ has a zero column; moreover, $\rank H_Z=LN_{\mathrm{eq}}$ and $\rank H_X=LN_{\mathrm{var}}$, so $\mathcal C_{\mathrm{gad}}$ encodes $M_{\mathrm{gad}}-LN_{\mathrm{eq}}-LN_{\mathrm{var}}=0$ logical qubits.

Write $(x_s,y_s)\in\F^{N_{\mathrm{var}}}\times\F^{N_{\mathrm{eq}}}$ for the $X$ component in layer $s\in[L]$.
The $X$ error $P_{\mathrm{gad}}$ with $(x_s,y_s)=(0,\sigma_\star)$
in every layer has weight $L|\sigma_\star|=L$, and its $Z$-syndrome in layer $s$ is $Ax_s+(Dy)_s$, which equals $\sigma_\star$ for $s=1$ and $\sigma_\star+\sigma_\star=0$ for $s\ge 2$.
For any $X$ correction $(x,y)$ matching this syndrome with weight at most $K<L$, the pigeonhole principle gives some layer $j\in[L]$ with $y_j=0$.
Summing the first $j$ layer equations ($Ax_1+y_1=\sigma_\star$ and $Ax_s+y_s+y_{s-1}=0$ for $2\le s\le j$) telescopes $y_1,\ldots,y_{j-1}$ to yield $A\sum_{s\le j}x_s=\sigma_\star$.
The resulting solution has weight at most $\sum_{s\le j}|x_s|$, hence at most the weight of the correction,
so both weights must equal $K$ and an $r$-clique exists. Conversely, any weight-$K$ solution of $Ax=\sigma_\star$
placed in $x_1$ alone (with all other blocks zero) matches the syndrome with weight $K$. This establishes~(b).
\end{proof}

\begin{lemma}\label{lem:data-code}
For every sufficiently large integer $M_{\mathrm{gad}}$, one can construct in $\poly(M_{\mathrm{gad}})$ time an asymptotically good binary CSS qLDPC code $\mathcal C_{\mathrm{data}}$ of length $n_0=\Theta(M_{\mathrm{gad}}^2)$, dimension $k_0=\Theta(n_0)$, distance $d_0=\Theta(n_0)$, and constant check weights and qubit degrees (independent of $M_{\mathrm{gad}}$) such that:
\begin{enumerate}[(a)]
 \item its $Z$-check matrix $H_Z^{\mathrm{data}}$ has distinct nonzero columns (hence no nonzero $X$ operator of weight $1$ or $2$ has zero $Z$-syndrome on $\mathcal C_{\mathrm{data}}$); and
 \item $\mathcal C_{\mathrm{data}}$ admits no nontrivial tensor decomposition.
\end{enumerate}
\end{lemma}
\begin{proof}
We construct $\mathcal C_{\mathrm{data}}$ in three steps: choosing an asymptotically good base code of length $\Theta(M_{\mathrm{gad}}^2)$, removing zero and duplicate $Z$-columns, and passing to an indecomposable tensor factor.

\paragraph{Base code of length $\Theta(M_{\mathrm{gad}}^2)$.}
We first construct an asymptotically good binary CSS qLDPC code $\mathcal C_{\mathrm{data}}$ of length $n_0=\Theta(M_{\mathrm{gad}}^2)$ (chosen superlinear in $M_{\mathrm{gad}}$ so that a logical operator has weight $\Omega(M_{\mathrm{gad}}^2)$, easily accommodating $O(M_{\mathrm{gad}})$ well-separated coupling qubits in Lemma~\ref{lem:coupled-code}).
Such lengths are available in the construction of Panteleev and
Kalachev~\cite{PanteleevKalachev2022}: for a suitable prime
$\ell\equiv 1\pmod 4$ independent of $M_{\mathrm{gad}}$, their construction has
length $\Theta((\ell')^3)$ for all sufficiently large primes
$\ell'\equiv 1\pmod{4\ell}$, since $\ell$ is then a quadratic residue
modulo $\ell'$ by quadratic reciprocity. The prime number theorem for
arithmetic progressions guarantees such a prime $\ell'$ between $M_{\mathrm{gad}}^{2/3}$ and $2M_{\mathrm{gad}}^{2/3}$ for all sufficiently
large $M_{\mathrm{gad}}$, and we find one in $\poly(M_{\mathrm{gad}})$ time by trial division.

\paragraph{Eliminating zero and duplicate $Z$-columns.}
To enforce~(a) (which prevents cheap local $X$-changes on $\mathcal C_{\mathrm{data}}$ from lowering the correction weight in Lemma~\ref{lem:coupled-code}), note that a zero column of $H_Z^{\mathrm{data}}$ gives a single-qubit $X$ stabilizer,
and equal nonzero columns give a two-qubit $X$ stabilizer, since the distance
exceeds $2$. Discard the zero columns and merge each class $Q$ of equal
nonzero columns into one representative qubit: keep the common column in $H_Z^{\mathrm{data}}$ and replace the columns of $Q$ in $H_X^{\mathrm{data}}$ by their bitwise XOR (parity).
CSS commutativity is preserved because every row of $H_Z^{\mathrm{data}}$ is constant on $Q$, so its inner product with any row of $H_X^{\mathrm{data}}$ depends only on the parity on $Q$. Each class $Q$ lies in the support of some $Z$ check and thus has bounded size, keeping check weights and qubit degrees bounded.
Clearly $\rank H_Z^{\mathrm{data}}$ is unchanged. Let $\Phi_X$ denote the linear map on $\operatorname{rowspace}(H_X^{\mathrm{data}})$ that drops zero columns of $H_Z^{\mathrm{data}}$ and sums coordinates within each class $Q$. Its kernel consists of $X$ stabilizers having arbitrary support on the zero columns of $H_Z^{\mathrm{data}}$ and even weight on every equal-column class $Q$, which is precisely the subspace generated by the single-qubit and pairwise $X$ stabilizers above---having one independent generator per removed qubit.
Hence $\rank H_X^{\mathrm{data}}$ drops by the exact number of removed qubits, so the number of logical qubits $k_0$ is unchanged.
The distance decreases by at most a constant factor, since a logical
$X$ lifts to one qubit per occupied class and a logical $Z$ lifts to
the whole class.

\paragraph{Eliminating nontrivial tensor decompositions.}
To enforce~(b), put both check matrices of $\mathcal C_{\mathrm{data}}$ in reduced row echelon form (RREF) and join
qubits that occur in a common row of either RREF matrix. The connected
components give the tensor factors.
Indeed, across any tensor decomposition, the restriction of an RREF row
to a factor not containing its pivot belongs to the same row space and has zeros in all pivot columns, so it must vanish; hence every RREF row lies inside a single factor.
Choose a factor of largest
rate (at least $k_0/n_0>0$) and restrict the original sparse checks to it; by definition of a tensor decomposition, these restricted checks generate the factor's stabilizer group, and restricting the rows of $H_Z^{\mathrm{data}}$ to a subset of columns preserves distinct nonzero columns. This factor has
at least the original rate and distance $\Omega(M_{\mathrm{gad}}^2)$, so its length---bounded below by its distance and above by $n_0$---is still
$\Theta(M_{\mathrm{gad}}^2)$.
\end{proof}

\begin{lemma}\label{lem:coupled-code}
Given $\mathcal C_{\mathrm{gad}},P_{\mathrm{gad}}$ from Lemma~\ref{lem:clique-gadget} and $\mathcal C_{\mathrm{data}}$ from Lemma~\ref{lem:data-code} for sufficiently large $M_{\mathrm{gad}}$, one can construct in $\poly(M_{\mathrm{gad}})$ time a binary CSS qLDPC code $\mathcal C$ of length $n=n_0+M_{\mathrm{gad}}=\Theta(M_{\mathrm{gad}}^2)$ with $k=\Theta(n)$, $d=\Theta(n)$, and constant check weights and qubit degrees, together with an $X$ error $P_\star$ of weight $3L$, such that:
\begin{enumerate}[(a)]
 \item $\mathcal C$ admits no nontrivial tensor decomposition;
 \item $P_\star$ anticommutes with a nontrivial logical $Z$ operator $\overline Z$ of $\mathcal C$; and
 \item the minimum correction weight for the syndrome of $P_\star$ on $\mathcal C$ is $3L-1$ if the graph contains an $r$-clique, and $3L$ otherwise.
\end{enumerate}
\end{lemma}
\begin{proof}
We couple $\mathcal C_{\mathrm{data}}$ and $\mathcal C_{\mathrm{gad}}$ via a depth-three CNOT circuit $U$, verify indecomposability using the absence of zero columns in $H_Z,H_X$, and compute the minimum correction weight for the planted error $P_\star$.

\paragraph{Coupling circuit and Pauli conjugation.}
Choose a nontrivial logical $Z$ operator $\overline Z$ of $\mathcal C_{\mathrm{data}}$ by
Gaussian elimination. Write $g_1,\ldots,g_{M_{\mathrm{gad}}}$ for the qubits of $\mathcal C_{\mathrm{gad}}$
and $S_{\mathrm{gad}}=\{i\in[M_{\mathrm{gad}}]:g_i\in\supp(P_{\mathrm{gad}})\}$ (so $|S_{\mathrm{gad}}|=L$). In $\supp(\overline Z)$ choose a qubit
$\alpha_i$ for each $i\in[M_{\mathrm{gad}}]$ and two further qubits $\beta_i,\beta'_i$ for each
$i\in S_{\mathrm{gad}}$, all at pairwise distance at least $5$ in the check-connectivity
graph of $\mathcal C_{\mathrm{data}}$. A greedy choice suffices since $|\overline Z|\ge d_0=\Omega(M_{\mathrm{gad}}^2)$, we pick $M_{\mathrm{gad}}+2L\le 3M_{\mathrm{gad}}$ qubits, and every ball of radius $4$ has bounded size.

Apply a depth-three CNOT circuit $U=U_2U_1$ to $\mathcal C_{\mathrm{data}}\otimes\mathcal C_{\mathrm{gad}}$: first $U_1$ applies CNOT gates from
$g_i$ to $\beta_i$ and $\beta'_i$ for each $i\in S_{\mathrm{gad}}$, then $U_2$ applies CNOT gates from $\alpha_i$ to $g_i$
for each $i\in[M_{\mathrm{gad}}]$. Under conjugation $P\mapsto UPU^\dagger$, single-qubit Paulis on each coupled group transform as
\begin{equation}\label{eq:cnot-table}
\begin{aligned}
 X_{\alpha_i}&\mapsto X_{\alpha_i}X_{g_i}, &
 X_{\beta_i}&\mapsto X_{\beta_i}, &
 X_{\beta'_i}&\mapsto X_{\beta'_i}, &
 X_{g_i}&\mapsto X_{g_i}X_{\beta_i}X_{\beta'_i}\ \ (i\in S_{\mathrm{gad}}),\\
 Z_{\alpha_i}&\mapsto Z_{\alpha_i}, &
 Z_{\beta_i}&\mapsto Z_{\beta_i}Z_{\alpha_i}Z_{g_i}, &
 Z_{\beta'_i}&\mapsto Z_{\beta'_i}Z_{\alpha_i}Z_{g_i}, &
 Z_{g_i}&\mapsto Z_{\alpha_i}Z_{g_i},
\end{aligned}
\end{equation}
while $X_{g_i}\mapsto X_{g_i}$ for $i\notin S_{\mathrm{gad}}$, and all unchosen qubits are untouched.
Conjugating the checks of $\mathcal C_{\mathrm{data}}\otimes\mathcal C_{\mathrm{gad}}$ by $U$
gives a CSS qLDPC code $\mathcal C$ of length $n=n_0+M_{\mathrm{gad}}$ with constant check weights and qubit degrees. The number of logical
qubits is unchanged. Conjugation in either direction increases Pauli
weight by at most a factor of $8$ (at most $2$ per CNOT layer), so $k=\Theta(n)$ and $d=\Theta(n)$.

\paragraph{Indecomposability.}
Suppose for contradiction that $\mathcal C$ factors across a nontrivial partition
of the qubits. The restriction of any stabilizer to either factor is
then a stabilizer. By separation (distance $\ge 5$), each original check of $\mathcal C_{\mathrm{data}}$ meets
at most one chosen qubit. Each $\alpha_i$ belongs to an $X$ check of $\mathcal C_{\mathrm{data}}$: otherwise $Z_{\alpha_i}$ would commute with all checks, making it either a weight-$1$ logical operator (contradicting $d_0>1$) or a single-qubit stabilizer that splits off $\{\alpha_i\}$ as a tensor factor (contradicting Lemma~\ref{lem:data-code}\,(b) since $n_0>1$).
By~\eqref{eq:cnot-table}, this check acquires $X_{g_i}$ under $U$.
If $\alpha_i$ and $g_i$ lay in different factors, restricting the transformed
check to the factor containing $\alpha_i$ removes $X_{g_i}$ (leaving $X_{\alpha_i}$ and no other chosen qubit); undoing $U$ via $U^\dagger=U_1 U_2$ then maps $X_{\alpha_i}$ to $X_{\alpha_i}X_{g_i}$ (or $X_{\alpha_i}X_{\beta_i}X_{\beta'_i}X_{g_i}$ for $i\in S_{\mathrm{gad}}$), producing a
stabilizer of $\mathcal C_{\mathrm{data}}\otimes\mathcal C_{\mathrm{gad}}$ whose restriction to $\mathcal C_{\mathrm{gad}}$ is $X_{g_i}$. This is impossible
since $H_Z$ has no zero column (Lemma~\ref{lem:clique-gadget}).
Next, for $i\in S_{\mathrm{gad}}$, each of $\beta_i,\beta'_i$ belongs to a $Z$ check of $\mathcal C_{\mathrm{data}}$ (by Lemma~\ref{lem:data-code}\,(a)), which acquires $Z_{\alpha_i}Z_{g_i}$ by~\eqref{eq:cnot-table}. If $\beta_i$ lay outside the factor containing both $\alpha_i$ and $g_i$, restricting the transformed check to the factor of $\beta_i$ leaves $Z_{\beta_i}$ (with no $\alpha_i,g_i,\beta'_i$), and undoing $U$ maps $Z_{\beta_i}\mapsto Z_{\beta_i}Z_{g_i}$, yielding a stabilizer restricting to $Z_{g_i}$ on $\mathcal C_{\mathrm{gad}}$---impossible since $H_X$ has no zero column. The same holds for $\beta'_i$. Thus every gate of $U$ acts within a single factor; undoing $U$ would
then split $\mathcal C_{\mathrm{data}}$ itself, contradicting Lemma~\ref{lem:data-code}\,(b). This proves~(a).

\paragraph{Planted error and minimum correction weight.}
Consider the weight-$3L$ $X$ error on the data qubits
\[
 P_\star=\prod_{i\in S_{\mathrm{gad}}}X_{\alpha_i}X_{\beta_i}X_{\beta'_i},\qquad
 U^\dagger P_\star U=\left(\prod_{i\in S_{\mathrm{gad}}}X_{\alpha_i}\right)\otimes P_{\mathrm{gad}}.
\]
Under $U_1$, the twin operators $Z_{\beta_i}Z_{\beta'_i}$ map to $(Z_{\beta_i}Z_{g_i})(Z_{\beta'_i}Z_{g_i})=Z_{\beta_i}Z_{\beta'_i}$, and $U_2$ leaves each of $Z_{\alpha_i},Z_{\beta_i},Z_{\beta'_i}$ unchanged; thus $U\overline Z U^\dagger=\overline Z$. Since $L$ is odd and $\supp(P_\star)\subseteq\supp(\overline Z)$ has size $3L$, $P_\star$ anticommutes
with $\overline Z$, proving~(b).

For~(c), we may restrict to $X$ corrections, since removing the $Z$ component
preserves the syndrome of $P_\star$ and cannot increase the weight.
Before conjugation by $U$, any $X$ correction for $P_\star$ consists of an $X$
correction $x$ for the syndrome of $P_{\mathrm{gad}}$ on $\mathcal C_{\mathrm{gad}}$ and an $X$ correction
$c_{\mathrm{data}}$ on $\mathcal C_{\mathrm{data}}$ matching the syndrome of $c_0=\prod_{i\in S_{\mathrm{gad}}}X_{\alpha_i}$.
For $c_{\mathrm{data}}=c_0$, conjugation~\eqref{eq:cnot-table} maps $X_{\alpha_i}X_{g_i}^{x_i}$ to $X_{\alpha_i}X_{\beta_i}^{x_i}X_{\beta'_i}^{x_i}X_{g_i}^{1-x_i}$ on $\{\alpha_i,\beta_i,\beta'_i,g_i\}$ for $i\in S_{\mathrm{gad}}$ (weight $1+x_i+x_i+(1-x_i)=2+x_i$) and leaves $X_{g_i}^{x_i}$ unchanged (weight $x_i$) for $i\notin S_{\mathrm{gad}}$, where $x_i\in\F$ is the bit of $x$ on $g_i$. The total weight is
$2L+|x|$.

To see that changing $c_{\mathrm{data}}$ cannot reduce this weight, let $z=c_{\mathrm{data}}+c_0$
in the binary representation. Each connected component of $\supp(z)$
has zero $Z$-syndrome on $\mathcal C_{\mathrm{data}}$ and hence has at least $3$ qubits by Lemma~\ref{lem:data-code}\,(a).
In any connected graph on at least $3$ vertices, every vertex has at least $2$ other vertices within distance $2$; thus each chosen qubit in $\supp(z)$ has at
least $2$ other qubits of $\supp(z)$ within distance $2$.
By pairwise distance at least $5$, these qubits are unchosen and the radius-$2$ balls around the chosen qubits in $\supp(z)$ are pairwise disjoint.
By~\eqref{eq:cnot-table}, flipping an input bit on $\alpha_i$ toggles only $(\alpha_i,g_i)$ (and flipping $\beta_i$ or $\beta'_i$ toggles only itself), so changing a chosen bit affects at most $2$ output qubits under $U$,
whereas each of its $2$ matched unchosen bits (zero in $c_0$ and untouched by $U$) adds $+1$ to the weight, preventing any net weight decrease.
Minimizing $2L+|x|$ via Lemma~\ref{lem:clique-gadget}\,(b), the minimum correction weight for the syndrome of $P_\star$ is
\[
 \begin{cases}
  2L+K=3L-1,&\text{if the graph contains an $r$-clique},\\
  2L+K+1=3L,&\text{otherwise},
 \end{cases}
\]
which proves~(c).
\end{proof}

\begin{proof}[Proof of Theorem~\ref{thm:tradeoff-lower}]
Consider the universal deterministic minimum-weight decoder and the constant $a>0$ in the theorem.
We consider the sequential implementation throughout and include the
uniform parallel implementation when it uses polynomially many processors.

\paragraph{Choosing the code family.}
Given any sufficiently large $N$-vertex graph and $2\le r\le N$, apply Lemmas~\ref{lem:clique-gadget}--\ref{lem:coupled-code} to construct the coupled CSS qLDPC code $\mathcal C$ of length $n=n_0+M_{\mathrm{gad}}$ and planted $X$ error $P_\star$ of weight $3L$. By Lemma~\ref{lem:clique-gadget}\,(a) and Lemma~\ref{lem:data-code}, $N<M_{\mathrm{gad}}<n=\Theta(M_{\mathrm{gad}}^2)=O(N^{12}\log^2 N)$, so
the construction and preprocessing take polynomial time in $N$, and
$N\le n\le N^{O(1)}$ with exponents independent of $r$.
To obtain a single code family and a single noise distribution that simultaneously defeat both implementations (when the polynomial-processor parallel implementation is also considered), suppose for contradiction that for each $r$ and every sufficiently large graph,
at least one implementation under consideration decoded the syndrome
of $P_\star$ within $n^a$ steps. Run the sequential decoder alone if only
the sequential bound is at issue. When both implementations are
under consideration, simulate them in alternating steps and read
the correction weight from the first to finish. Each parallel step
takes $n^{O(1)}$ time to simulate by uniformity and the polynomial
bound on the number of processors.
By Lemma~\ref{lem:coupled-code}\,(c), the returned minimum weight ($3L-1$ vs.\ $3L$) decides \textsc{Clique} on all sufficiently large graphs in time $N^c$
for a common constant $c$ independent of $r$. For each $r$, we could
absorb the running times on the finitely many exceptions into $f(r)$,
even without a computable bound on their sizes. This contradicts $\textsc{Clique}\notin\mathsf{FPT}_{\mathrm{uni}}$.

Thus there exists an $r$ such that there are arbitrarily large graphs on which
every implementation under consideration takes more than $n^a$ steps
to decode the syndrome of $P_\star$. Since $n\ge N$, we can select such
instances with strictly increasing block lengths. Their codes $\mathcal C$ form
our family (with $k=\Theta(n)$ and $d=\Theta(n)$ by Lemma~\ref{lem:coupled-code}).

\paragraph{Independent errors.}
Now let $0<p\le 1$. For each code in the family, apply $X$ independently with
probability $p$ to each qubit in $\supp(P_\star)$ and nowhere else.
For any set of $s$ qubits, the probability that all of them are in
error is $p^s$ if the set lies in $\supp(P_\star)$ and $0$ otherwise.
This proves Eq.~\eqref{eq:noise}. The error equals $P_\star$ with probability
$p^{3L}$. Since $r$ is constant throughout the family and $N\le n$, we have $3L=3(r(r-1)(2\lceil\log_2 N\rceil+1)+1)\le b\log n$
for a constant $b>0$ independent of $p$. The same error $P_\star$ therefore
gives the lower bound $p^{3L}\ge p^{b\log n}=n^{-b\log(1/p)}$ in
Eq.~\eqref{eq:tradeoff-lower} and, for the uniform parallel implementation
with polynomially many processors, in Eq.~\eqref{eq:tradeoff-lower-par}.
\end{proof}

\end{document}